\documentclass[a4paper,USenglish,cleveref,autoref,nolineno]{socg-lipics-v2021}
\usepackage{thm-restate}
\makeatletter
\@ifundefined{newcounteralias}{}{%
  \renewcommand\thmt@autorefsetup{%
    \@xa\def
    \csname\thmt@envname autorefname\@xa\endcsname
    \@xa{\thmt@thmname}%
  }%
}
\makeatother
\crefname{observation}{Observation}{Observations}
\Crefname{observation}{Observation}{Observations}

\usepackage{xspace, mathtools, dsfont}
\usepackage{tikz}
\usetikzlibrary{decorations.pathreplacing, calligraphy, arrows.meta, shapes.geometric}
\usepackage[ruled,lined,noend]{algorithm2e}
\SetArgSty{textup}

\SetCommentSty{algcommentfont}
\SetKwComment{Comment}{\textcolor{black!50}{//}\ }{}
\newcommand{\AlgBlockSkip}{\vspace{0.8ex}}
\SetKwProg{Upon}{upon}{ do}{}
\SetKwInOut{Param}{Parameters}
\SetKwInOut{State}{State}
\SetKwInOut{Notation}{Notation}

\definecolor{pink}{RGB}{238,51,119}
\definecolor{blue}{RGB}{0,119,187}
\definecolor{green}{RGB}{0,153,136}
\definecolor{lightblue}{RGB}{51,187,238}
\definecolor{orange}{RGB}{238,119,51}
\definecolor{red}{RGB}{204,51,17}

\newcommand{\ALG}{\textnormal{\textsc{Alg}}\xspace}
\newcommand{\OPT}{\textnormal{\textsc{Opt}}\xspace}
\newcommand{\ReluctantSweeper}{\textnormal{\textsc{ReluctantSweeper}}\xspace}
\newcommand{\RS}{\textnormal{\textsc{RS}}\xspace}
\newcommand{\delay}{\mathrm{delay}}
\newcommand{\Delay}{\mathrm{Delay}}

\newcommand{\dist}{\mathrm{dist}}
\newcommand{\core}{\mathrm{core}}
\newcommand{\reach}{\mathrm{reach}}
\newcommand{\gap}{\mathrm{gap}}
\newcommand{\svis}{s^{\mathrm{vis}}}
\newcommand{\E}{\mathds{E}}
\newcommand{\ALGdelay}{\ensuremath{\ALG_{\textup{delay}}}\xspace}
\newcommand{\ALGmove}{\ensuremath{\ALG_{\textup{move}}}\xspace}
\newcommand{\RSdelay}{\ensuremath{\RS_{\textup{delay}}}\xspace}
\newcommand{\RSmove}{\ensuremath{\RS_{\textup{move}}}\xspace}
\newcommand{\Mend}{M_{\mathrm{end}}}
\newcommand{\Mtow}{M_{\mathrm{to}}}
\newcommand{\Maway}{M_{\mathrm{away}}}
\newcommand{\logscales}{\lceil\log_{\bn} n\rceil}
\newcommand{\bn}{b(n)}
\newcommand{\gn}{\gamma(n)}
\newcommand{\Ltow}{\Lambda_{\mathrm{to}}}
\newcommand{\Laway}{\Lambda_{\mathrm{away}}}
\newcommand{\Lunv}{\Lambda_{\mathrm{unv}}}
\newcommand{\Lexc}{\Lambda_{\mathrm{exc}}}
\renewcommand{\O}{\mathcal O}
\newcommand{\Z}{\mathds Z}

\tikzset{
  >=stealth,
  every picture/.append style={line cap=round},
  every node/.style={font=\small},
  home/.style={line width=1.6pt,orange},
  optpath/.style={line width=1.1pt,green,dashed},
  req/.style={circle,draw=black,fill=blue,inner sep=1.6pt},
  reqseg/.style={line width=1.1pt,blue},
  crit/.style={circle,draw=black,fill=red,inner sep=2pt},
  exc/.style={line width=1.2pt,orange,-{Stealth}},
  vmove/.style={line width=1.2pt,orange,dashed,-{Stealth}},
  optdot/.style={diamond,fill=green,inner sep=2.1pt},
  offset/.style={line width=0.9pt,black,|-|},
  homept/.style={diamond,fill=orange,inner sep=2.1pt},
  vhomept/.style={diamond,draw=orange,fill=white,line width=1pt,inner sep=1.8pt},
  brace/.style={decorate,decoration={calligraphic brace,amplitude=4pt},thick},
  forced/.style={line width=1.2pt,black},
  class1/.style={line width=.5pt,green},
  class1arrival/.style={circle,fill=green,inner sep=.7pt},
  class2/.style={line width=.8pt,lightblue},
  class2arrival/.style={line width=.4pt,circle,draw=black,fill=lightblue,inner sep=1.1pt},
  class3/.style={line width=1.1pt,blue!70!black},
  class3arrival/.style={line width=.5pt,circle,draw=black,fill=blue!70!black,inner sep=1.6pt},
  deadline/.style={draw=black,fill=red,regular polygon,regular polygon sides=3,inner sep=.6pt},
}

\usepackage{xcolor}
\newif\ifdeferredproof
\newcommand{\deferredproof}{\global\deferredprooftrue}
\newcommand{\deferredfootnote}{{\renewcommand{\thefootnote}{$\ast$}\footnotetext{The formal proof is deferred to the appendix.}}}
\makeatletter
\renewcommand{\@upn}[1]{\textup{#1}\ifdeferredproof{$^\ast$}\global\deferredprooffalse\fi}
\makeatother

\title{Tight Bounds for Non-Clairvoyant\\ Service 
with Delay on the Line}

\hideLIPIcs  
\titlerunning{Tight Bounds for Non-Clairvoyant Service with Delay on the Line}

\author{Marcin Bienkowski}{University of Wroc{\l}aw, Poland}{marcin.bienkowski@cs.uni.wroc.pl}{https://orcid.org/0000-0002-2453-7772}{Supported by Polish National Science Centre grant 2022/45/B/ST6/00559.}
\author{Martin B{\"o}hm}{University of Wroc{\l}aw, Poland}{boehm@cs.uni.wroc.pl}{https://orcid.org/0000-0003-4796-7422}{Supported by Polish National Science Centre grant 2022/47/D/ST6/02864.}
\author{Yann Disser}{TU Darmstadt, Germany}{disser@mathematik.tu-darmstadt.de}{https://orcid.org/0000-0002-2085-0454}{}
\author{Ji{\v{r}}{\'\i} Sgall}{Charles University, Prague, Czech Republic}{sgall@iuuk.mff.cuni.cz}{https://orcid.org/0000-0003-3658-4848}{}
\author{Linda Thelen}{TU Darmstadt, Germany}{thelen@mathematik.tu-darmstadt.de}{https://orcid.org/0009-0006-1625-0567}{Supported by a doctoral scholarship from the Studienstiftung des deutschen Volkes.}
\authorrunning{M. Bienkowski, M. B{\"o}hm, Y. Disser, J. Sgall, and L. Thelen}
\Copyright{Marcin Bienkowski, Martin B{\"o}hm, Yann Disser, Ji{\v{r}}{\'\i} Sgall, and Linda Thelen}
\supplementdetails[subcategory={{Lean 4 formalization}}, linktext={\newline https://github.com/licsth/nonclairvoyant-osd-line-formalization}]{{Software}}{https://github.com/licsth/nonclairvoyant-osd-line-formalization}

\begin{document}

\maketitle

\begin{abstract}

    We consider online service with delay, where requests for points of a metric space arrive over time and need to be served by a single server visiting the requested points.
    Movement is instantaneous and incurs a cost equal to the distance.
    Requests do not need to be served immediately, but delayed service incurs a cost governed by delay cost functions attached to each request.
    After several improvements, the best known competitive ratio for this problem so far is logarithmic in the size~$n$ of the metric space.
    No better results were known even for line metrics, randomized algorithms and with clairvoyance, i.e., delay functions being revealed upon arrival of the corresponding request.
    We provide the first sublogarithmic competitive ratio for uniform line metrics with a deterministic and non-clairvoyant algorithm and prove that it is best possible even for randomized non-clairvoyant algorithms on the line.

\end{abstract}

\section{Introduction}\label{sec:intro}

In \emph{online service with delay}, introduced by Azar, Ganesh, Ge and Panigrahi~\cite{AzGaGP21}, there is an~$n$-point metric space and a single server occupying one of its points.
Requests arrive over time at points of the metric space, and each request has to eventually be served by moving the server to the requested point.
To exploit spatial locality of requests, an algorithm may delay the service and serve requests in batches, e.g., it may travel to a remote point only once sufficiently many requests are pending there.
However, each request incurs a~\emph{delay cost}, which is a~non-decreasing function of the time between its arrival and its service.
The goal is to minimize the total distance traveled by the server plus the total delay cost of all requests.
An extreme case of a delay function is a \emph{deadline}, in which case the delay cost is zero up to and including the deadline, and infinite afterwards.
This variant is usually referred to as \emph{online service with deadlines}.

This problem is naturally presented as an online problem, where the algorithm learns about a request only upon its arrival.
The performance of an online algorithm is measured by its \emph{competitive ratio}, which is the worst-case ratio of the cost of the algorithm to the cost of an~optimal offline solution that knows all requests in advance.

This formulation leads to two different settings, depending on what an online algorithm knows about the delay function of a request.
In the \emph{clairvoyant} setting, the algorithm learns the whole delay function of a request upon its arrival, whereas a \emph{non-clairvoyant} algorithm learns the delay function only as the delay is incurred, i.e., at any time it knows only the delay cost that each pending request has accumulated so far.

\subsection{Previous results}
\label{sec:previous}

For clairvoyant algorithms on general metric spaces, a series of results~\cite{AzGaGP21,AzaTou19,Touito23} improved the best known upper bound on the competitive ratio to $\O(\log n)$, and the last of them gives a~deterministic algorithm.
Its analysis is known to be tight~\cite{DisThe25}.
Perhaps surprisingly, the best known lower bounds are merely constant:~$4$ for deterministic algorithms~\cite{BBBCDF21} and $e$ for randomized ones~\cite{LuReLT26}.

For non-clairvoyant algorithms, the competitive ratios are much higher.
The currently best deterministic algorithm, due to Touitou, achieves a~ratio of $\O(\sqrt n\log n)$~\cite{Touito25}.
This ratio is tight up to a~logarithmic factor already on weighted stars, where a~lower bound of $\Omega(\sqrt n)$ holds for both deterministic~\cite{AzGaGP21} and randomized algorithms~\cite{LeUmXi23}.

Better ratios for non-clairvoyant algorithms are known for \emph{uniform lines}, i.e., for lines with~$n$ equidistant points.
For such metrics, the deterministic algorithm of~\cite{BiKrSc18} achieves a~ratio of $\O(\log n)$, and its analysis is tight~\cite{DisThe25}.

\subsection{Our contribution}\label{sec:results}

In this paper, we focus on uniform lines.
Such metrics are of particular interest for this problem, as the best known clairvoyant lower bounds are attained on line metrics and the analysis of the best known clairvoyant algorithm for general metrics~\cite{Touito23} is tight already on line metrics~\cite{DisThe25}.

We break the logarithmic barrier for \emph{clairvoyant} algorithms on the uniform line with a \emph{deterministic, non-clairvoyant} algorithm.

\begin{restatable}{theorem}{ubtheorem}\label{thm:ub}
  There is an $\O(\log n/\log\log n)$-competitive deterministic non-clairvoyant algorithm for online service with delay on a uniform line with $n$ points.
\end{restatable}

We complement \Cref{thm:ub} with a matching lower bound, which holds even for randomized algorithms, and in the special case of deadlines.

\begin{restatable}{theorem}{lbtheorem}\label{thm:lb}
  Every randomized non-clairvoyant algorithm for online service with deadlines (or delay) on a uniform line with $n$ points has competitive ratio $\Omega(\log n/\log\log n)$ against an oblivious adversary.
\end{restatable}

Together, \Cref{thm:ub,thm:lb} show that both the deterministic and the randomized competitive ratios of the non-clairvoyant variant on the uniform line are $\Theta(\log n/\log\log n)$.
Hence, an algorithm with ratio $o(\log n/\log\log n)$ on the uniform line, if it exists, has to be clairvoyant.

All our results are formally verified in the Lean~4 proof assistant.\footnote{The formalization is available at \url{https://github.com/licsth/nonclairvoyant-osd-line-formalization}.}

\subsection{Related work}
\label{app:related}

\subparagraph{Multi-level aggregation.}

A problem closely related to service with delay is \emph{multi-level aggregation} (MLA)~\cite{BBBCDF16}.
In this problem, requests with delay costs or deadlines arrive at the nodes of a weighted rooted tree, and an algorithm may serve any set of pending requests by paying the weight of the minimal subtree that spans these requests and the root.
MLA is a special case of service with delay on a tree, in which the server has to return to the root after serving each batch of requests~\cite{Touito23}.
In particular, the best known lower bounds for clairvoyant service with delay ($4$ for deterministic algorithms and $e$ for randomized ones) are attained already for MLA on line metrics~\cite{BBBCDF21,LuReLT26}.

For MLA on line metrics, these bounds are tight up to an additive term of $1$~\cite{BBCJSS13,BBBCDF16,LuReLT26}.
On general trees, a line of papers~\cite{BBBCDF16,BuFeNT17,AzaTou19,AzaTou20,LinTur26,AhCKPZ26} culminated in the currently best competitive ratio of $\O(D)$, where $D$ is the depth of the tree.
In terms of the number~$n$ of nodes, the best known ratio is $\O(\log n)$~\cite{AzaTou20}.

\subparagraph{Problems with delays and deadlines.}

Service with delay belongs to a broader family of online problems in which an algorithm may postpone requests and serve them in batches, but incurs a cost for delaying them.
This setting has been considered for many classical online problems: paging~\cite{GuKuPa20,BoDiTh26,NaoTsa26}, matching~\cite{EmKuWa16,AzChKa17,AACCGK17,AzReVa21}, list update~\cite{AzLeVa24}, set cover~\cite{AzChKT20,LeUmXi23}, and network design~\cite{AzaTou19,AzaTou20,BiBoBM22,LeUmXi23,Touito23a}.
The problem has also been considered for variants with multiple servers, which can be viewed as adding a delay option to the classic $k$-server problem~\cite{AzGaGP21,GuKuPa21}.

\subparagraph{Reordering buffer management.}

Finally, another closely related problem is reordering buffer management (see~\cite{Engler18} and the references therein).
There, requests incur no delay cost, but at any time at most $k$ requests may be pending.
While no reduction (in either direction) between the two problems is known, the ideas for buffer reordering on the line~\cite{GamSeg09} have been adapted to create an~$\O(\log n)$-competitive algorithm for service with delay on the uniform line~\cite{BiKrSc18}.
Moreover, the $\O(\log n)$-competitive algorithm of~\cite{GamSeg09} is still the best known one for buffer reordering on the line.
The algorithmic ideas presented in this paper might thus be useful for improving the bounds for buffer reordering on the line.

\section{Model and preliminaries}\label{sec:model}

We consider \emph{online service with delay}~\cite{AzGaGP21} on a \emph{uniform line}, i.e., on a line metric with $n$ equidistant points, which we identify with the integers $1,2,\dots,n$ with metric $d(x,y)=|x-y|$.
Requests for points of the line are released over time and need to be served by a single server.
Each request~$r$ is associated with a tuple $(p_r;a_r,\delay_r)$ consisting of its position~$p_r\in\{1,2,\dots,n\}$, its arrival time $a_r\ge0$, and its \emph{delay cost function} $\delay_r\colon\mathbb R_{\ge0}\to\mathbb R_{\ge0}$, which is continuous, non-decreasing and unbounded, with $\delay_r(0)=0$.

A solution is a schedule of the server, which starts at a given point of the line and moves instantaneously from point to point at finitely many times $0\le t_1\le t_2\le\dots$.
A move costs the distance traveled and visits all points in between.
Each request~$r$ is \emph{served} at the earliest time~$t\ge a_r$ at which the server visits~$p_r$, and incurs the \emph{delay cost} $\delay_r(t-a_r)$.
Before that, it is \emph{pending}.
At each time~$t$, first all requests with arrival time~$t$ arrive, then the server moves, serving each pending request it visits.

The objective is to minimize the total distance traveled by the server plus the total delay cost of all requests.
We use the name of an algorithm also for its cost, and for an algorithm \ALG we write $\ALG=\ALGmove+\ALGdelay$, where \ALGmove is the total distance traveled and~\ALGdelay the total delay cost.

Online service with delay is an online problem in the sense that requests are only revealed once they arrive.
We consider \emph{non-clairvoyant} algorithms, which learn a delay function only as the delay is incurred, i.e., at time~$t$ they know $\delay_r(\tau)$ only for all $\tau\le t-a_r$.

In \emph{online service with deadlines}, each request~$r$ comes with a deadline at or after~$a_r$ instead of a delay function, and must be served by its deadline; equivalently, its delay cost is~$0$ up to its deadline and infinite afterwards.
Once a request has reached its deadline, we call it \emph{due}.
A non-clairvoyant algorithm learns the deadline of a request only when the request becomes due, and may then still move to its position.
Online service with deadlines reduces to online service with continuous delay\footnote{This is folklore; see, e.g., \cite[Section~1.1]{Touito25}.
  Given an algorithm $\mathcal A$ for delay, an algorithm for deadlines simulates $\mathcal A$ on the instance in which each deadline becomes a delay function that is $0$ up to the deadline and then rises to $2n$ within a short stretch of virtual time inserted right after the deadline.
  Whenever a request is still pending for $\mathcal A$ at the end of this stretch, the algorithm for deadlines serves it by a detour, which costs at most~$2n$ and is paid for by the delay cost of $\mathcal A$.
  An optimal solution for deadlines has no delay cost on this instance, so the optimum does not increase.}: upper bounds for delay carry over to deadlines, and lower bounds for deadlines carry over to delay.

We evaluate online algorithms by competitive analysis, i.e., on each instance we compare the cost~\ALG of an online algorithm with the cost~\OPT of an optimal offline solution, which knows the entire input from the beginning.
An algorithm is \emph{$\rho$-competitive} if $\ALG\le\rho\cdot\OPT$ on every instance, and a randomized algorithm is $\rho$-competitive if $\E[\ALG]\le\rho\cdot\OPT$ on every instance that is fixed in advance, i.e., against an \emph{oblivious adversary}.
The \emph{competitive ratio} of an algorithm is the infimum of all~$\rho$ for which it is $\rho$-competitive.

\section{The algorithm}\label{sec:alg}

\subsection{Overview}
Algorithm~\ref{alg:ub} states our algorithm, which we call \ReluctantSweeper (\RS in short).
Our algorithm keeps its server at a \emph{home}, a point of the line.
It waits until the pending requests on one side of the home have accumulated about as much delay as it costs to walk to them, which triggers a \emph{service}.
During a service, the algorithm serves these requests by an \emph{excursion}, a round trip away from the home.
After an excursion to distance $d$, the home moves only~$d/\gamma$ towards the served requests, where $\gamma$ is the \emph{reluctance}.
In addition, at every scale $k$, each time the home has moved another $b^{k+1}$ in total, the server \emph{sweeps}: it visits all points within distance~$3b^{k+1}$ of the home and returns.

\begin{algorithm}[tbp]
  \caption{\ReluctantSweeper}
  \label{alg:ub}
  \DontPrintSemicolon
  \linespread{0.95}\selectfont 
  \Param{scale base $\bn$; reluctance $\gn$}
  \Notation{$\dist_r\coloneq|p_r-h|$,
    $\Delay_\sigma(x)\coloneq\sum_{r\in R_\sigma:\,\dist_r\in(0,x]}\delay(r)$}
  \BlankLine
  $h\gets v\gets$ start point\Comment*[r]{home and virtual home}
  $M\gets0$\Comment*[r]{total virtual home movement}
  $\lambda\gets0$\Comment*[r]{number of services}
  \Upon(\Comment*[f]{side $\sigma$ is full}){\textup{$\Delay_\sigma(x)\ge x$ for some $\sigma\in\{+1,-1\}$ and $x>0$}}{
  $\lambda\gets\lambda+1$; \ $\sigma_\lambda\gets\sigma$\Comment*[r]{service $\lambda$, on side $\sigma_\lambda$}
  $d_\lambda\gets\max\{\dist_r: r \in R_{\sigma_\lambda},\Delay_{\sigma_\lambda}(\dist_r)\ge{\dist_r}/2\}$ \Comment*[r]{critical request distance}
  \AlgBlockSkip
  \Comment{excursion}
  walk $h\leadsto h+2\sigma_\lambda d_\lambda\leadsto h$\;
  \AlgBlockSkip
  \Comment{sweeps}
  \For{$k\in\{0,\dots,\logscales-1\}$ s.t. $z\cdot \bn^{k+1}\in(M,M+{d_\lambda}/{\gn}]$ for a $z\in\Z$}{
    walk $h\leadsto h+3\bn^{k+1}\leadsto h-3\bn^{k+1}\leadsto h$\;
  }
  \AlgBlockSkip
  \Comment{virtual home move}
  $v\gets v+\sigma_\lambda \cdot {d_\lambda}/{\gn}$, \ $M\gets M+{d_\lambda}/{\gn}$\;
  \AlgBlockSkip
  \Comment{home move}
  $\ell_\lambda\gets\lfloor|v-h|\rfloor$\Comment*[r]{length of the home move}
  walk $h\leadsto h'\coloneq h+\ell_\lambda\cdot\mathrm{sgn}(v-h)$\;
  $h\gets h'$\Comment*[r]{new home position}
  }
\end{algorithm}

\Cref{sec:cost} establishes that the cost analysis reduces to the movement cost only, the excursions cost $\O(\gamma)$ per unit that the home moves, and the sweeps $\O(1)$ per unit of home movement at each of the $\O\bigl(\smash{\frac{\log n}{\log b}}\bigr)$ scales.
\Cref{sec:main} shows that the home moves $\O(\OPT)$ in total as long as~$\gamma\sim b $.
The overall cost is $\O\bigl(b+\smash{\frac{\log n}{\log b}}\bigr)\OPT$, so a larger $b$ makes the sweeps cheaper but the excursions more expensive.
Setting $b(n)=\log n/\log\log n$, dependent on the number $n$ of points on the line, balances the two at $\O(\log n/\log\log n)$, and \Cref{sec:lb} shows that this trade-off is unavoidable.

\subsection{Definition}\label{sec:def}

\ReluctantSweeper has two parameters, which depend on the number $n$ of points on the line: the \emph{scale base} $\bn$ with $2\le \bn\le n$ and the \emph{reluctance} $\gn\ge1$ for moving its \emph{home} $h$.
Moreover, the algorithm keeps track of a \emph{virtual home} $v$, initially $v=h$, which is a continuous version of the home's position, so that we can ensure the home is at integer positions throughout.

\subparagraph*{When to act.}
In the deadlines setting, an online algorithm should always delay actions until the next deadline expires, as waiting costs nothing and reveals new information.
We transfer this idea to the delay setting by waiting until the requests on one side of the server have accumulated delay proportional to the cost of serving them.
Their delay up to this point can be seen as free, since it costs no more than the travel for serving them, and serving any later cannot be less than half as expensive as serving now (since delay is non-decreasing).
We therefore pretend this option does not exist and the requests have to be served at this time.

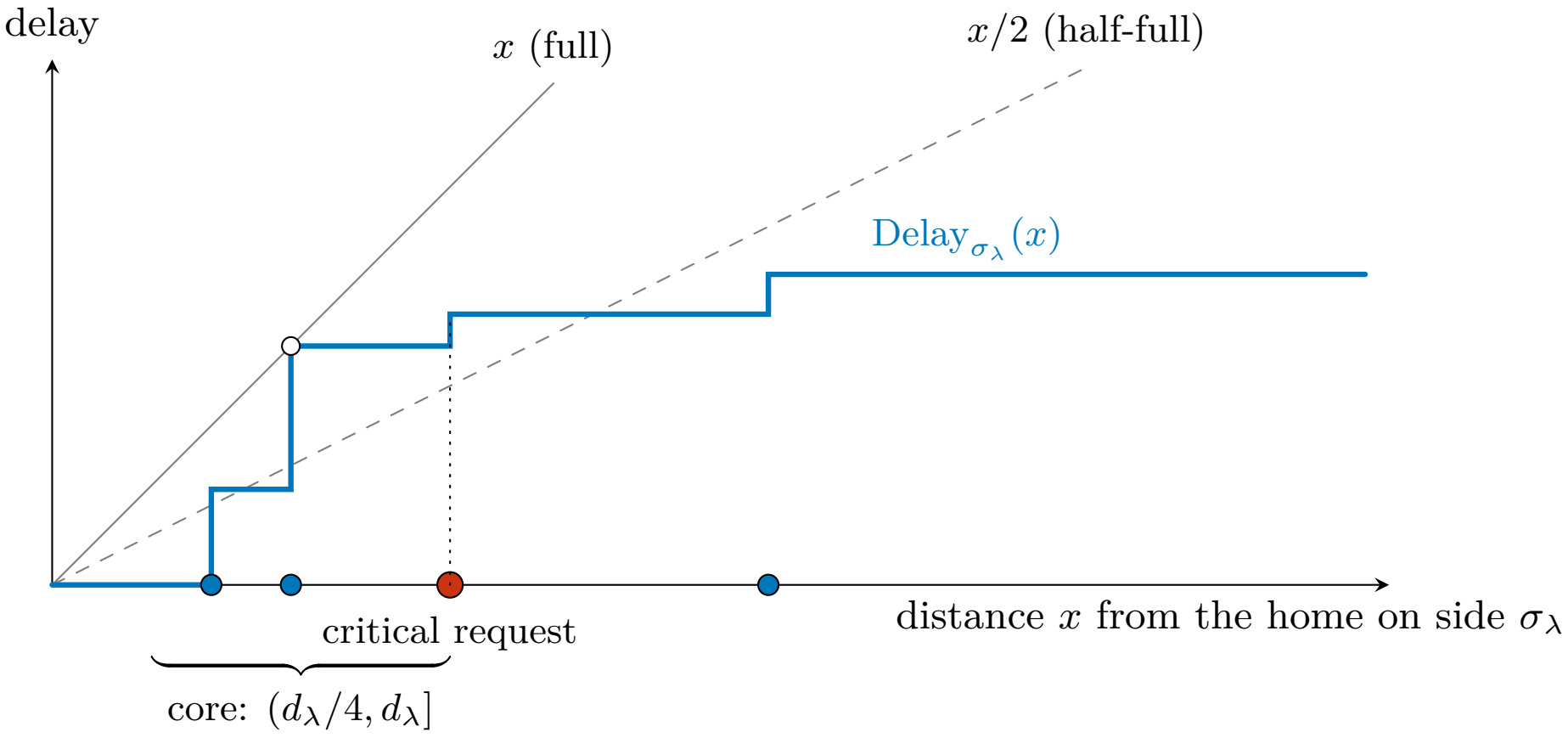
\begin{figure}[tbp]
  \centering
  \begin{tikzpicture}[x=0.62cm,y=0.62cm]
    \draw[->] (0,0) -- (16.8,0) node[below left, xshift=1.5cm] {distance $x$ from the home on side $\sigma_\lambda$};
    \draw[->] (0,0) -- (0,6.6) node[above] {delay};
    \draw[thin,gray] (0,0) -- (6.3,6.3) node[above,black,font=\footnotesize] {$x$ (full)};
    \draw[thin,gray,dashed] (0,0) -- (13,6.5) node[above,black,font=\footnotesize] {$x/2$ (half-full)};
    \draw[blue,line width=1.2pt] (0,0) -- (2,0) -- (2,1.2) -- (3,1.2) -- (3,3) -- (5,3) -- (5,3.4) -- (9,3.4) -- (9,3.9) -- (16.5,3.9);
    \node[blue,font=\footnotesize] at (11.5,4.35) {$\Delay_{\sigma_\lambda}(x)$};
    \foreach \x in {2,3,9}{\node[req] at (\x,0) {};}
    \node[crit] at (5,0) {};
    \node[below,font=\footnotesize] at (5,-0.2) {critical request};
    \node[circle,draw=black,fill=white,inner sep=1.4pt] at (3,3) {};
    \draw[brace] (5,-0.9) -- (1.25,-0.9) node[midway,below=4pt,font=\footnotesize] {core: $(d_\lambda/4,d_\lambda]$};
    \draw[dotted] (5,0) -- (5,3.4);
  \end{tikzpicture}
  \caption{
    (Half-)Fullness, the critical request and the core of a service.
    Each dot on the~$x$-axis represents a pending request.
    The delay $\Delay_{\sigma_\lambda}(x)$ of the pending requests on side $\sigma_\lambda$ within distance $x$ is drawn in blue.
    The side is full where $\Delay_{\sigma_\lambda}$ touches the line $x$ (white dot).
    The critical request (red), at distance $d_\lambda$, is the farthest request at which $\Delay_{\sigma_\lambda}$ is on or above the line $x/2$.
    The core (\Cref{def:core}), at distances in $(d_\lambda/4,d_\lambda]$, has delay at least~${\Delay_{\sigma_\lambda}(d_\lambda)-\Delay_{\sigma_\lambda}(d_\lambda/4)\ge d_\lambda/2-d_\lambda/4}$.}\label{fig:delays}
\end{figure}

To make this precise, let $R$ be the set of requests that are pending at the current time, and let $R_\sigma\subseteq R$ be the subset of these requests that are on side $\sigma\in\{-1,1\}$ of $h$, i.e.,~$R_\sigma=\{r\in R: \mathrm{sgn}(p_r-h)=\sigma\}$.
For a request $r\in R$, we write $\delay(r)\coloneq\delay_r(t-a_r)$ for its current delay and $\dist_r\coloneq|p_r-h|$ for its distance from the home.
Refer to \Cref{fig:delays} alongside the following definitions.

\begin{definition}[full, half-full, critical request]\label{def:full}
  For a side $\sigma\in\{+1,-1\}$ of the home and a real~$x>0$, we define
  \[
    \Delay_\sigma(x)\coloneq\sum_{r\in R_\sigma:\ \dist_r\in(0,x]}\delay(r).
  \]
  Side $\sigma$ of the home is \emph{full at distance $x>0$} if $\Delay_\sigma(x)\ge x$, and \emph{half-full at distance $x$} if~$\Delay_\sigma(x)\ge x/2$.
  It is \emph{full} if it is full at some distance, and in that case, the \emph{critical request} of side $\sigma$ is the farthest request $r\in R$ from the home on side $\sigma$ such that $\sigma$ is half-full at distance~$\dist_r$.
\end{definition}

When a side becomes full, \ReluctantSweeper performs a \emph{service} on the full side (if both sides are full, it picks one).
We number the services $1,2,\dots$ in the order in which \ReluctantSweeper performs them and write $\Lambda$ for the set of all services.
For service~$\lambda \in \Lambda$, we act as if the critical request on the full side is due and serve everything up to it, i.e., all requests such that the side is half-full at their distances.
Serving everything that is half-full ensures that moving towards the critical request does not create over-full distances, so that delay does not exceed the movement cost and we can consider it free (Lemmas \ref{lem:inv} and \ref{lem:delay} prove this formally).

\subparagraph*{Serving early or late.}
In the deadlines setting, the loss of an online algorithm compared to the optimum offline solution comes entirely from deciding whether to serve a request before its deadline (\emph{early}) or at its deadline (\emph{late}).
For delay, we consider a request late when it is critical.
In the early case, it can happen that another request would later force us to pass by the served request's position, so that the cost of serving early was wasted entirely.
In the late case, the algorithm might be far from the request when it is due, while it was closer at some earlier time, so that the difference between these distances is wasted.
We aim to minimize the cost wasted in both cases through the algorithm design described below.

\subparagraph*{Excursions.}

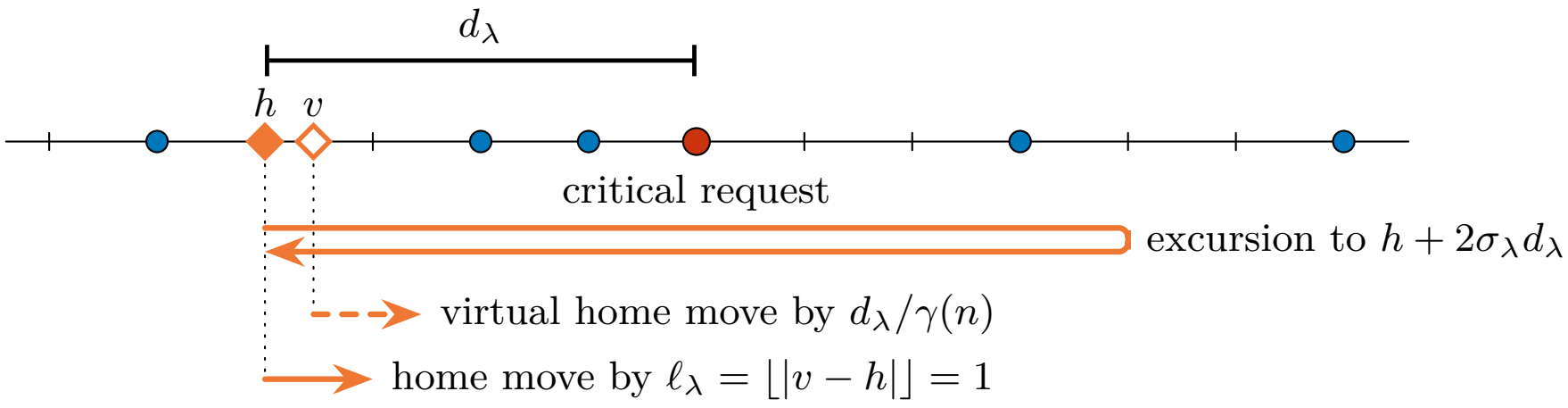
\begin{figure}[tbp]
  \centering
  \begin{tikzpicture}[x=0.8cm,y=0.8cm]
    \draw[dotted] (0,0) -- (0,-2.2);
    \draw[dotted] (0.45,0) -- (0.45,-1.6);
    \draw[thin] (-2.4,0) -- (10.6,0);
    \foreach \x in {-2,...,10}{\draw[thin] (\x,0.08) -- (\x,-0.08);}
    \foreach \x in {-1,2,3,7,10}{\node[req] at (\x,0) {};}
    \node[crit] at (4,0) {};
    \node[below,font=\footnotesize] at (4,-0.15) {critical request};
    \node[homept] at (0,0) {};
    \node[above,font=\footnotesize] at (0,0.08) {$h$};
    \node[vhomept] at (0.45,0) {};
    \node[above,font=\footnotesize] at (0.45,0.08) {$v$};
    \draw[offset] (0,0.75) -- (4,0.75) node[midway,above,font=\footnotesize] {$d_\lambda$};
    \draw[exc,rounded corners=2pt] (0,-0.8) -- (8,-0.8) -- (8,-0.91) node[right,black,font=\footnotesize] {excursion to $h+2\sigma_\lambda d_\lambda$} -- (8,-1.02) -- (0,-1.02);
    \draw[vmove] (0.45,-1.6) -- (1.45,-1.6) node[right,black,font=\footnotesize] {virtual home move by $d_\lambda/\gn$};
    \draw[exc] (0,-2.2) -- (1,-2.2) node[right,black,font=\footnotesize] {home move by $\ell_\lambda=\lfloor|v-h|\rfloor=1$};
  \end{tikzpicture}
  \caption{
    Excursion and home moves of a service $\lambda$ on side $\sigma_\lambda=+1$.
    Each dot on the line is a pending request, and the home $h$ is the filled orange diamond.
    The critical request (red) is at distance $d_\lambda$ from the home.
    The excursion walks to $h+2\sigma_\lambda d_\lambda$ and back, so it serves all pending requests on side $\sigma_\lambda$ within distance $2d_\lambda$, but not the one beyond.
    Then the virtual home $v$ (unfilled orange diamond) moves $d_\lambda/\gn$ towards side $\sigma_\lambda$, and the home follows it by~$\ell_\lambda=\lfloor|v-h|\rfloor$, here $1$.}
  \label{fig:excursion}
\end{figure}

A service $\lambda$ must serve its critical request, which is late by definition.
Additionally, it has the option to serve other requests early.
It does so for all requests that can cheaply be added onto the tour to the critical request, so that little is wasted if it turns out that this service was unnecessary.
More precisely, we define $d_\lambda$ as the distance of the critical request from the home.
In the excursion, the server walks from $h$ to $h+2\sigma_\lambda d_\lambda$ and back to~$h$, serving all requests that are at most twice as far as the critical one (\Cref{fig:excursion}).
The loss for serving early on an excursion is then only a constant times the cost of serving the (late) critical request.

\subparagraph*{Sweeps.}
We use sweeps to ensure that the wasted cost for serving late is not too high.
In particular, we want to guarantee that no request is ever more than $\O(\bn)$ times farther from the home than it used to be.
We achieve this by serving every request within distance $3\bn^{k+1}$ whenever the home has moved another $\bn^{k+1}$ units, at every scale~$k\in\{0,1,\dots,\logscales-1\}$.

More precisely, let $M$ be the total distance that the virtual home moved so far.
We define the \emph{interval} of $\lambda$ to be $(M,M+d_\lambda/\gn]$.
For every \emph{scale} $k\in\{0,1,\dots,\smash[b]{\logscales}-1\}$ such that this interval contains a multiple of $\bn^{k+1}$, the server \emph{sweeps at scale $k$}: it walks from~$h$ to $h+3\bn^{k+1}$, then to $h-3\bn^{k+1}$, and back to $h$.

Once the home has moved more than $\O(\bn)$ times its distance from a request, this distance traveled away from the request triggers a sweep, and this sweep serves the request, so that requests stay within $\O(b)$ times their previous distance (this is formally proven in \Cref{lem:cover}).
Therefore, the loss for late service in excursions is capped at $\O(\bn)$.
However, sweeps cost~$\Theta\bigl(\smash{\frac{\log n}{\log \bn}}\bigr)$ times the home moves that trigger them.

\subparagraph*{(Virtual) home moves and reluctance.}
When a request becomes critical, the home must move closer to the request.
In particular, moving at most $d_\lambda/\gn$ towards the critical request implies that the competitive ratio can be no less than $\Omega(\gn)$:
Suppose requests with immediate deadlines appear repeatedly at the same point at distance $1$.
The offline optimum serves the requests by moving to the requested point at cost $1$, while the online algorithm only reduces the distance by a factor $1-1/\gn$, and has to travel its distance to the requested point at every subsequent request.
Therefore, it has cost at least $\sum_{i=0}^\infty (1-1/\gn)^i={\gn}$.

In the other extreme, suppose the home always moves completely to the critical request after an excursion.
Then, sweeps are triggered by the full lengths of the excursions, so that the total cost is $\Theta\bigl(\smash{\frac{\log n}{\log \bn}}\bigr)$ times the cost of excursions, and excursions might cost $\Theta(\bn)\OPT$.
Combined, the total cost of the algorithm is $\Theta\bigl(\bn\cdot \smash{\frac{\log n}{\log \bn}}\bigr)\OPT=\Omega(\log n)\OPT$, which is the trade-off exhibited by lazy algorithms in \cite{DisThe25}.

To circumvent this, the home moves only a $1/\gn\sim 1/\bn$ fraction of the lengths of excursions.
Then, as before, excursions account for $\O(\bn)\OPT$.
However, home moves make up only $1/\bn$ of these excursions, so that the home moves only $\O(1)\OPT$ in total\footnote{This is a simplification of the actual argument in \Cref{sec:main}. We argued that, when a request becomes due, the home is at most a factor~$\O(\bn)$ farther from it than at any earlier time, so that late excursions lose only factor~$\O(\bn)$ over the best local change to our schedule, but this needs to be proven also in comparison to \OPT.}, and sweeps cost $\O\bigl(\smash{\frac{\log n}{\log \bn}}\bigr)\OPT$.
Combined, the algorithm has cost $\O\bigl(\bn+\smash{\frac{\log n}{\log \bn}}\bigr)\cdot \OPT$, which balances at a competitive ratio of $\O(\log n/\log \log n)$.

We make the home movement precise by moving the virtual home $d_\lambda/\gn$ toward the full side $\sigma_\lambda$.
The home follows the virtual home in integer steps.
Formally, if $\ell_\lambda\coloneq\lfloor|v-h|\rfloor\ge 1$, the server walks distance $\ell_\lambda$ towards $v$, and the endpoint of this walk becomes the new home.
Home moves are illustrated in \Cref{fig:excursion}.

\subparagraph*{Feasibility and non-clairvoyance.}
Every request is eventually served, as delay cost functions are unbounded.
Since \ReluctantSweeper uses only the positions and the current delay of the pending requests, it is non-clairvoyant.

\section{Proof overview}

Throughout the rest of the paper, \RS denotes Algorithm~\ref{alg:ub} and its cost.
We first argue that delay costs no more than movement overall, so the analysis reduces to bounding the movement cost against \OPT's cost.
The total movement is made up of excursions, sweeps and home moves, and we compare each of them to the total virtual home movement.
Let
\[
  \Mend=\frac1\gn\sum_{\lambda\in\Lambda}d_\lambda
\]
be the value of the total virtual home movement $M$ at the end of the execution.
We prove the following cost bound in \Cref{sec:cost}.
\begin{restatable}{proposition}{propCost}\label{prop:cost}
  $\RS=\O\bigl(\gn+\smash{\frac{\log n}{\log \bn}}\bigr)\cdot \Mend$.
\end{restatable}

In \Cref{sec:main}, we then show that the virtual home moves at most $\O(\OPT)$, as long as the reluctance $\gn$ is sufficiently large.

\begin{restatable}{proposition}{propVirtualHomeMove}\label{prop:virtualHomeMove}
  If $\gn\ge336\bn$, then $\Mend\le3\,\OPT$.
\end{restatable}

Together, these bounds allow us to compare the cost of \RS with the cost of \OPT and choose a parameter $\bn$ to optimize the competitive ratio.

\ubtheorem*

\begin{proof}
  We run Algorithm~\ref{alg:ub} with the scale base $\bn\coloneq\log n/\log\log n$ if $n\ge16$ and~$\bn\coloneq2$ otherwise (logarithms are to base $2$), so $2\le \bn\le n$, and with the reluctance~$\gn\coloneq336\bn$.
  As argued in \Cref{sec:def}, \RS is non-clairvoyant.
  Moreover,
  \begin{align*}
    \RS & = \O\left(\gn+\frac{\log n}{\log \bn}\right)\cdot \Mend &  & \text{(by \Cref{prop:cost})}            \\
        & = \O\left(\bn+\frac{\log n}{\log \bn}\right)\cdot\OPT   &  & \text{(by \Cref{prop:virtualHomeMove})} \\
        & = \O(\log n/\log\log n)\cdot\OPT.                       &  & \qedhere
  \end{align*}
\end{proof}

\section{Proof of \texorpdfstring{\Cref{prop:cost}}{Proposition \ref{prop:cost}}}\label{sec:cost}

From now on, we fix an instance, i.e., a uniform line with $n$ points and a sequence of requests on it, and write $b\coloneq b(n)$ and $\gamma\coloneq\gamma(n)$.
In this section, we prove that the total cost of \ReluctantSweeper is at most $\O(\gamma+\log n/\log b)\cdot \Mend$, so that it suffices to compare $\Mend$ against \OPT's cost.
First, we argue that the total delay cost can be bounded by the movement cost by proving that no side ever becomes more than full (\Cref{lem:inv}).
The movement cost comes from excursions, sweeps and home moves, which we bound separately.
The excursions cost at most $4\gamma\Mend$ (\Cref{obs:exc}), the home moves at most $\Mend$ (\Cref{obs:home}), and the sweeps cost~$\O\bigl(\smash{\frac{\log n}{\log b}}\bigr)\cdot \Mend$ (\Cref{lem:sweep}).

For the delay, recall that \RS lets the delay on a side grow until the side is full.
The algorithm then serves all requests on this side within distance $2d_\lambda$ from the home and moves~$d_\lambda/\gamma$ towards the full side.
The next lemma shows that the delay never gets beyond being full.

\deferredproof
\deferredfootnote
\begin{restatable}[delay invariant]{lemma}{delayinvariant}\label{lem:inv}
  Throughout the execution, $\Delay_\sigma(x)\le x$ for both sides $\sigma$ and all $x>0$.
\end{restatable}

\begin{proof}[Proof idea]
  Since delay is continuous and a full side triggers a service, it suffices to show that the walks of a service $\lambda$ maintain the invariant.
  Excursions and sweeps only remove requests, so we consider only home moves.
  On side $\sigma_\lambda$, every request $r$ remaining after the excursion lies beyond~$2d_\lambda$, hence beyond the critical request, so $\sigma_\lambda$ is not half-full at distance~$\dist_r$:~$\Delay_{\sigma_\lambda}(\dist_r)<\dist_r/2$.
  The home move has length $\ell_\lambda\le d_\lambda<\dist_r/2$, so the new distance of~$r$ is at least~$\dist_r/2$, i.e., more than the delay within the old distance.
  On side~$-\sigma_\lambda$, the home moves away from the remaining requests, so that the delay within a fixed distance can only decrease.
\end{proof}

With this, we obtain that the total delay cannot be more than the total distance walked by the server.
\begin{lemma}[delay]\label{lem:delay}
  $\RSdelay\le\RSmove$.
\end{lemma}
\begin{proof}
  By \Cref{lem:inv}, every walk of \RS serves requests with total delay at most the distance walked, and requests arriving at the server's position cost zero delay.
\end{proof}

Next, we bound the movement cost of \RS.
Excursions and home moves can easily be bounded in terms of the total virtual home movement $\Mend$.

\begin{observation}[excursions]\label{obs:exc}
  Since the excursion of each service $\lambda$ walks at most $2d_\lambda$ out and back, the excursions have total length at most $\sum_{\lambda\in\Lambda}4d_\lambda=4\gamma\Mend$.
\end{observation}

\begin{observation}[home moves]\label{obs:home}
  Since the home follows the virtual home, the home moves have total length $\sum_{\lambda\in\Lambda}\ell_\lambda\le\Mend$.
\end{observation}

For the sweeps, we also need to account for the fact that a service may trigger sweeps at multiple scales.

\begin{lemma}[sweeps]\label{lem:sweep}
  All sweeps together cost $\O\bigl(\smash{\frac{\log n}{\log b}}\bigr)\cdot \Mend$.
\end{lemma}
\begin{proof}
  Fix a scale $k$.
  For each sweep at scale $k$, let $\lambda$ be its service and $(M, M+d_\lambda/\gamma]$ its interval.
  By definition of the algorithm, $zb^{k+1}\in (M, M+d_\lambda/\gamma]\subseteq (0, \Mend]$ for some~$z \in \Z$, and $zb^{k+1}$ is unique to this sweep, as intervals for distinct services are disjoint.
  Hence, there are at most~$\Mend/b^{k+1}$ sweeps at scale $k$.
  A sweep walks $3b^{k+1}$ to one side, $6b^{k+1}$ to the other side and $3b^{k+1}$ back, so it costs $12b^{k+1}$.
  In total, sweeps at scale $k$ cost at most~$12b^{k+1}\cdot \Mend/b^{k+1}=12\Mend$.
  Summing over the $\lceil\log_\bn n\rceil$ scales gives the claim.
\end{proof}

Finally, we can combine the bounds on excursions, sweeps and home moves to bound the total cost of \RS in terms of $\Mend$.

\propCost*
\begin{proof}
  \RS's server moves only at excursions, sweeps and home moves, i.e., its movement cost is the sum of these components.
  We can calculate
  \begin{align*}
    \RSmove+\RSdelay & \le 2\,\RSmove                                                              &  & \text{(by \Cref{lem:delay})}                                                 \\
                     & \le 2\bigg(4\gamma+\O\bigg(\frac{\log n}{\log \bn}\bigg)+1\bigg)\cdot\Mend. &  & \text{(by Obs.~\ref{obs:exc} and~\ref{obs:home}, \Cref{lem:sweep})} \qedhere
  \end{align*}
\end{proof}

It therefore suffices to bound the total virtual home movement $\Mend$ in terms of \OPT.

\section{Proof of \texorpdfstring{\Cref{prop:virtualHomeMove}}{Proposition \ref{prop:virtualHomeMove}}}\label{sec:main}

In this section we bound the total virtual home movement $\Mend$ by a constant times the cost of an optimal solution \OPT.

To this end, we fix an optimum offline solution \OPT.
We split the services by whether the virtual home moves towards or away from \OPT's server (see also \Cref{fig:towardsaway}).
The movement of the virtual home towards \OPT is at most its moves away from \OPT plus \OPT's moves, so it suffices to analyze moves away from \OPT (\Cref{sec:towards}).
If \RS's server moves away from \OPT, \OPT is not currently at the served requests.
Either \OPT has not served the requests that \RS serves, and then pays their delay (\Cref{sec:unvisited}), or it has served one of them and moved away, and then this move pays for \RS's movement (\Cref{sec:visited}).

For the analysis, we consider the execution split into \emph{steps}, where every service of \RS and every move of \OPT between adjacent points on the line constitute a new step.
Note that multiple steps can belong to one time.
We consider multiple services of \RS at one time ordered according to \Cref{alg:ub}, and simultaneous actions of \OPT and \RS are ordered in an arbitrary but fixed way.
"Before" and "after" refer to this fixed ordering of the steps.
Where it makes descriptions simpler, we identify a service of \RS with its step.

Let $o$ denote the position of \OPT's server.
For a step $s$, let $h(s)$, $v(s)$ and $o(s)$ be the positions of the home, the virtual home and \OPT at the start of step $s$, and ${\dist_r(s)\coloneq|p_r-h(s)|}$ the distance of a request $r$ that is pending at the start of step $s$.
For a service $\lambda$, we write~$h(\lambda)$,~$v(\lambda)$,~$o(\lambda)$ and $\dist_r(\lambda)$ for these values at the start of the step in which $\lambda$ occurs, and~$R_\sigma(\lambda)$ for the set of requests on side $\sigma$ of the home that are pending at the start of $\lambda$.

Refer to \Cref{fig:towardsaway} alongside the following definition.

\begin{definition}[towards and away services]\label{def:types}
  A service $\lambda$ is a \emph{towards service} if its virtual home move decreases the distance $|o-v|$ between \OPT and the virtual home by $d_\lambda/\gamma$, i.e., if~$\sigma_\lambda(o(\lambda)-v(\lambda))\ge d_\lambda/\gamma$, and an \emph{away service} otherwise.
  We write $\Ltow\subseteq \Lambda$ and $\Laway\subseteq \Lambda$ for the sets of towards and of away services.
\end{definition}
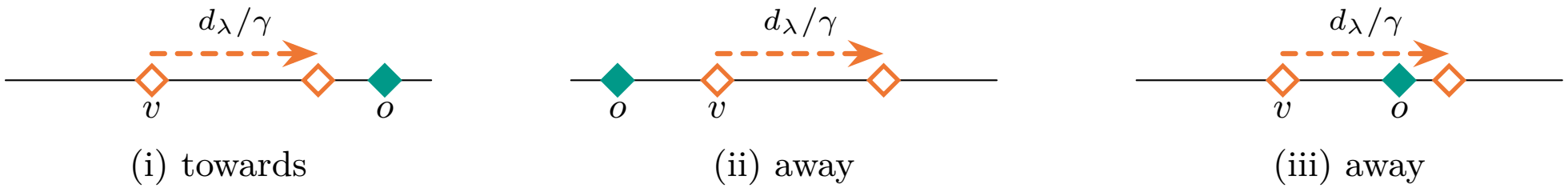
\begin{figure}[tbp]
  \centering
  \begin{tikzpicture}[x=0.55cm,y=0.55cm]
    \foreach \dx/\o/\lab in {0/4.5/{(i) towards}, 8.5/-0.5/{(ii) away}, 17/2.75/{(iii) away}}{
        \begin{scope}[xshift=\dx*0.55cm]
          \draw[thin] (-1.2,0) -- (5.2,0);
          \node[vhomept] at (1,0) {};
          \node[vhomept] at (3.5,0) {};
          \draw[vmove] (1,0.4) -- (3.5,0.4) node[midway,above,black,font=\scriptsize] {$d_\lambda/\gamma$};
          \node[below,font=\footnotesize] at (1,-0.1) {$v$};
          \node[optdot] at (\o,0) {};
          \node[below,font=\footnotesize] at (\o,-0.1) {$o$};
          \node[font=\footnotesize] at (2,-1.3) {\lab};
        \end{scope}
      }
  \end{tikzpicture}
  \caption{
    Three examples for \Cref{def:types}.\label{fig:towardsaway}
  }
\end{figure}

We define $\Mtow\coloneq\frac1\gamma\sum_{\lambda\in\Ltow}d_\lambda$ and $\Maway\coloneq\frac1\gamma\sum_{\lambda\in\Laway}d_\lambda$ for the virtual home movement caused by towards and by away services, respectively, so $\Mend=\Mtow+\Maway$.

\subsection{Towards services}\label{sec:towards}

Since \RS and \OPT start at the same position, before \RS can move towards \OPT, either \RS moves away from \OPT or \OPT moves away from \RS.
Thus, the total virtual home movement of \RS towards \OPT is at most the virtual movement away from \OPT, plus the total distance that \OPT has moved.
In a towards service, all virtual movement is towards \OPT, so its virtual movement can be bounded this way.

\deferredproof
\begin{restatable}[towards services]{lemma}{towardslemma}\label{lem:towards}
  $\Mtow\le\OPT+\Maway$.
\end{restatable}

So it remains to bound the virtual home movement in away services.

\subsection{Away services}

We show that away services cause \OPT to incur cost comparable to \RS's cost.
In away services, \OPT is on the side of the home away from the critical request, or no more than~$d_\lambda/\gamma$ beyond the home on the side of the critical request.
In particular, \OPT is not at or beyond the critical request.
Either \OPT has visited the critical request earlier and has since come back, and therefore moved far, or \OPT has not visited the critical request and pays its delay.
Since the critical request alone does not necessarily have to incur large delay, we consider not only it, but all requests at a comparable distance, for which we can show that their delay is indeed proportional to the triggering delay.
The following definition is also illustrated in \Cref{fig:delays}.

\begin{definition}[core]\label{def:core}
  The \emph{core} of a service $\lambda$ (denoted $\core(\lambda)$) consists of the requests pending on side $\sigma_\lambda$ at distance more than $d_\lambda/4$ and at most $d_\lambda$ from the home $h(\lambda)$, i.e.,
  $$
    \core(\lambda)=\{r\in R_{\sigma_\lambda}(\lambda): \dist_r(\lambda)\in (d_\lambda/4, d_\lambda]\}\subseteq R.
  $$
\end{definition}

The excursion of $\lambda$ serves all requests in its core.
Therefore, the cores of different services are disjoint.
We define visited and unvisited services based on whether \OPT has served a request in the core of the service before the service.
If it has visited some request of the core, this \emph{witness} takes the role of the critical request in the argument of the paragraph above.

\begin{definition}[visited services, witness]\label{def:witness}
  A service $\lambda$ is \emph{visited} if \OPT serves some request~$r\in \core(\lambda)$ before service $\lambda$.
  We then fix such a request and call it the \emph{witness} $r_\lambda$ of~$\lambda$.
  Otherwise,~$\lambda$ is \emph{unvisited}.
  We write $\Lunv$ for the set of unvisited services.
\end{definition}

\subsubsection{Unvisited away services}\label{sec:unvisited}

We charge the distance of unvisited services to \OPT's delay cost for their cores.

\begin{lemma}[unvisited services]\label{lem:unvisited}
  $\displaystyle\sum_{\lambda\in\Lunv}d_\lambda\ \le\ 4\,\OPT$.
\end{lemma}
\begin{proof}
  Let $\lambda\in\Lunv$ be an unvisited service, performed at time $t$.
  We show that its core has total delay at least $d_\lambda/4$ at the start of $\lambda$, and that \OPT pays at least this delay cost for it.

  Side $\sigma_\lambda$ is half-full at the distance $d_\lambda$ of the critical request, $\Delay_{\sigma_\lambda}(d_\lambda)\ge d_\lambda/2$, and by \Cref{lem:inv}, $\Delay_{\sigma_\lambda}(d_\lambda/4)\le d_\lambda/4$ at the start of $\lambda$.
  Therefore, the core has delay~$\Delay_{\sigma_\lambda}(d_\lambda)-\Delay_{\sigma_\lambda}(d_\lambda/4)\ge d_\lambda/4$.

  By definition of unvisited services, \OPT serves no request of $\core(\lambda)$ sooner than $t$.
  As~$\delay_r$ is non-decreasing, \OPT's delay cost for each $r\in\core(\lambda)$ is at least $\delay_r(t-a_r)=\delay(r)$.
  Since the cores of different services are disjoint, summing over all unvisited services gives $\sum_{\lambda\in\Lunv}d_\lambda/4\le\OPT$.
\end{proof}

\subsubsection{Visited away services}\label{sec:visited}

In the explanations and proofs of this subsection, we consider services to the right of the home,~$\sigma_\lambda=+1$.
Services on the left side are handled symmetrically.
We charge the cost~$d_\lambda/\gamma$ of a visited away service $\lambda$ to \OPT's cost for moving back after visiting the witness.
To this end, we measure how far \OPT is to the right of the home, $o-h$, and charge $d_\lambda/\gamma$ to the decrease of~$o-h$ between \OPT's visit to the witness and service $\lambda$.
As $o-h$ changes only when \OPT or the home move, the decreases of $o-h$ (charged by services on the right) and of $h-o$ (charged by services on the left) add up to at most $\OPT+\Mend$.
For this charging argument to work, the decrease must roughly equal $d_\lambda/\gamma$, and no part of a decrease may be charged too often.

First, we measure the decrease of $o-h$ between \OPT's visit of the witness and the service~$\lambda$.
To this end, let $\svis_\lambda$ be the step after \OPT has served the witness $r_\lambda$.
We can show that~$o-h$ decreases by roughly $\dist_{r_\lambda}(\svis_\lambda)$.
Formally, we round this value to a power of $2$ and consider the decrease of $o-h$ in intervals between powers of $2$.
\begin{definition}
  The \emph{level} of a service $\lambda \in \Laway\setminus\Lunv$ is the unique integer $i_\lambda\ge0$ that satisfies~$2^{i_\lambda}\le\dist_{r_\lambda}(\svis_\lambda)<2^{i_\lambda+1}$.
\end{definition}

We observe that $o-h$ is the nonnegative distance between \OPT and $h$ when \OPT is on the home's right.
In particular, since the witness $r_\lambda$ stays on the same side of the home for the entire time $r_\lambda$ is pending, $p_{r_\lambda}-h$ is the nonnegative distance between the home and the witness, so that $o-h$ is this distance when \OPT serves the witness.
\begin{observation}\label{cor:side}
  Let $\lambda$ be a service and $r\in\core(\lambda)$.
  Then $r$ is on side $\sigma_\lambda$ of the home at the start of every step $s$ during which $r$ is pending, that is, $p_r-h(s)=\dist_r(s)$ if $\sigma_\lambda=+1$.
\end{observation}

The next lemma formalizes that $o-h$ decreases from $2^{i_\lambda}$ to $2^{i_\lambda-1}$ between the start of step~$\svis_\lambda$ and the service.
This can fail only at level $0$, where $o-h$ may be $1$ both at the visit and at the start of $\lambda$.
But in this case, $\lambda$ moves the home, which $\Mend$ pays for.
We write~$\Lexc$ for this set of services where the decrease might not occur, namely
$$
  \Lexc \coloneq \{\lambda \in \Laway \setminus \Lunv: i_\lambda=0 \land \ell_\lambda \ge 1\}.
$$

\begin{lemma}\label{lem:level}
  If $\gamma\ge48b$, then for every $\lambda\in\Laway\setminus(\Lunv\cup\Lexc)$, $\sigma_\lambda\cdot (o(\svis_\lambda)-h(\svis_\lambda))\ge 2^{i_\lambda}$ and $\sigma_\lambda\cdot(o(\lambda)-h(\lambda))\le 2^{i_\lambda-1}$.
\end{lemma}
\begin{proof}
  We give the argument for $\sigma_\lambda=+1$; the case $\sigma_\lambda=-1$ is symmetric.
  At the start of~$\svis_\lambda$, \OPT is at $p_{r_\lambda}$, so $o-h=\dist_{r_\lambda}(\svis_\lambda)\ge2^{i_\lambda}$ by \Cref{cor:side} and the definition of the level.
  At the start of $\lambda$, $d_\lambda/\gamma<24b\cdot 2^{i_\lambda}/(48b)=2^{i_\lambda-1}$ by \Cref{cor:level} and $\gamma\ge48b$, and~$o-v<d_\lambda/\gamma<2^{i_\lambda-1}$ as $\lambda$ is an away service.
  It remains to translate this to $o-h$.

  Since $|v-h|<1$, we have that $o-h<2^{i_\lambda-1}+1$, and the left side is integral.
  For~${i_\lambda\ge1}$,~$2^{i_\lambda-1}$ is also an integer, so $o-h\le2^{i_\lambda-1}$.
  For $i_\lambda=0$, we only get $o-h\le1$.
  If it were~$1$, then~$v-h>1-d_\lambda/\gamma$ as $o-v<d_\lambda/\gamma$.
  The virtual home move moves $v$ by $d_\lambda/\gamma$ to the right, after which $v-h>1$, so the home move of $\lambda$ has length $\ell_\lambda=\lfloor|v-h|\rfloor\ge1$, contradicting~$\lambda\notin\Lexc$.
  Hence $o-h\le0<2^{-1}$.
\end{proof}

We later charge our cost $d_\lambda/\gamma$ to the decrease of $o-h$ from $2^{i_\lambda}$ down to $2^{i_\lambda-1}$.
This decrease amounts to $2^{i_\lambda-1}=\Omega(\dist_{r_\lambda}(\svis_\lambda))$, and we need to ensure that this covers $\Omega(d_\lambda/\gamma)$.
To this end, observe first that $d_\lambda < 4\dist_{r_\lambda}(\lambda)$, since $r_\lambda\in\core(\lambda)$.
It therefore suffices to show that~$\dist_{r_\lambda}(\svis_\lambda)=\Omega(\dist_{r_\lambda}(\lambda)/\gamma)$.
The sweeps guarantee this for $\gamma=\Theta(b)$: a sweep would serve the request before the home moves $\Omega(b)$ times farther from the request than it used to be.
The following lemma formalizes this.

\begin{lemma}\label{lem:cover}
  Let $r$ be a request, and let $s\le t$ be steps such that $r$ is pending at the start of both.
  Then $\dist_r(t)<3b\cdot\dist_r(s)$.
\end{lemma}
\begin{proof}
  Since the home sits at integer positions, $1\le\dist_r(s)<n\le b^{\lceil\log_b n\rceil}$, so there is a scale $k$ with $b^k\le\dist_r(s)<b^{k+1}$.
  Consider the first sweep at scale $k$ after the start of step~$s$, if there is one.
  Since sweeps at scale $k$ occur once per $b^{k+1}$ units of virtual home movement, the virtual home $v$ moved less than $b^{k+1}$ between $s$ and the sweep.
  As~$h$ is within distance~$1$ of $v$, the home stays within distance $b^{k+1}+2$ of $h(s)$.
  Therefore, $r$ is within distance~$\dist_r(s)+b^{k+1}+2<3b^{k+1}$ of the home at the sweep, and the sweep would serve $r$.
  As~$r$ is pending at the start of $t$, $t$ lies before this sweep (or there is none), and~$b^{k+1}\le b \cdot \dist_r(s)$ gives~${\dist_r(t)<\dist_r(s)+b^{k+1}+2\le3b \cdot \dist_r(s)}$.
\end{proof}

This yields that decreases of order $2^{i_\lambda}$ suffice to cover cost $\Theta(d_\lambda/b)$ for each service.

\begin{corollary}\label{cor:level}
  Let $\lambda\in \Laway\setminus \Lunv$, then $d_\lambda<24b\cdot 2^{i_\lambda}$.
\end{corollary}
\begin{proof}
  The witness $r_\lambda$ lies in $\core(\lambda)$, so it is pending at the start of service $\lambda$.
  \OPT serves~$r_\lambda$ before $\lambda$, so $r_\lambda$ is also pending at the start of $\svis_\lambda$.
  Therefore,
  \begin{align*}
    d_\lambda & < 4 \cdot \dist_{r_\lambda}(\lambda)         &  & \text{(as $r_\lambda\in\core(\lambda)$)}            \\
              & < 12b \cdot \dist_{r_\lambda}(\svis_\lambda) &  & \text{(by \Cref{lem:cover} with $s=\svis_\lambda$)} \\
              & < 24b \cdot 2^{i_\lambda}.                   &  & \text{(by the definition of the level)} \qedhere
  \end{align*}
\end{proof}

It remains to show that no part of a decrease is charged too often.
Services of different levels are charged to disjoint decreases of $o-h$, but services of the same level can be charged to the same part, if \OPT visits all their witnesses before it.
The next lemma shows that this costs only a factor $\O(b)$.

\deferredproof
\begin{restatable}{lemma}{chargedlemma}\label{lem:charged}
  If $\gamma\ge48b$, then $\displaystyle\sum_{\lambda\in\Laway\setminus(\Lunv\cup\Lexc)}d_\lambda\ \le\ 60b\,(\OPT+\Mend)$.
\end{restatable}
\begin{proof}[Proof idea]
  By \Cref{lem:level}, between the visit and each service $\lambda$ in the sum, $o-h$ (or $h-o$ for services on the left side) decreases from $2^{i_\lambda}$ to $2^{i_\lambda-1}$, and we charge $d_\lambda$ to this decrease.
  Such decreases for the same level and side happen in disjoint intervals of steps, and decreases for different levels or sides happen at different values of $o-h$, so their lengths add up to at most the total change of $o-h$, which is at most $\OPT+\Mend$.
  A decrease for level $i$ has length at least~$2^{i-1}$, and we show that the costs charged to it have total cost $\O(b\cdot 2^i)$.
  For a single service, this is \Cref{cor:level}.
  Several services charged to the same decrease have witnesses that \OPT visited before the decrease, so these are all pending at the start of the first of these services.
  The excursion of each service stops short of the next witness, so their distances add up to at most the distance of the last witness at the first service, which is~$\O(b\cdot 2^i)$ by \Cref{lem:cover}.
\end{proof}

The services in $\Lexc$ perform a home move each, so there are at most $\Mend$ of them.
Together with Lemmas~\ref{lem:unvisited} and~\ref{lem:charged}, this bounds all away services.
\begin{lemma}[away services]\label{lem:away}
  If $\gamma\ge48b$, then $\displaystyle\Maway\ \le\ \frac{84b}{\gamma}\,(\OPT+\Mend)$.
\end{lemma}
\begin{proof}
  Each $\lambda\in\Lexc$ has level $0$, so $d_\lambda<24b$ by \Cref{cor:level}, and its home move has length at least $1$ by definition of $\Lexc$.
  As the home moves have total length at most $\Mend$ (\Cref{obs:home}),~$|\Lexc|\le\Mend$.
  Every away service is unvisited, in $\Lexc$, or neither, so
  \begin{align*}
    \sum_{\lambda\in\Laway}d_\lambda & \le \sum_{\lambda\in\Lunv}d_\lambda+\sum_{\lambda\in\Lexc}d_\lambda+\sum_{\lambda\in\Laway\setminus(\Lunv\cup\Lexc)}d_\lambda                                                   \\
                                     & \le 4\,\OPT+24b\,\Mend+60b\,(\OPT+\Mend)                                                                                      &  & \text{(by \Cref{lem:unvisited,lem:charged})} \\
                                     & \le 84b\,(\OPT+\Mend).
  \end{align*}
  Dividing by $\gamma$ gives the claim.
\end{proof}

\subsection{Proof of \texorpdfstring{\Cref{prop:virtualHomeMove}}{Proposition \ref{prop:virtualHomeMove}}}\label{sec:closing}

\propVirtualHomeMove*
\begin{proof}
  As $\gamma\ge336b$, \Cref{lem:away} can be applied. We have
  \begin{align*}
    \Mend & = \Mtow+\Maway                                                               \\
          & \le \OPT+2\Maway                         &  & \text{(by \Cref{lem:towards})} \\
          & \le \OPT+\frac{168b}{\gamma}(\OPT+\Mend) &  & \text{(by \Cref{lem:away})}    \\
          & \le \frac32\OPT+\frac12\Mend,            &  & \text{(as $\gamma\ge336b$)}
  \end{align*}
  that is, $\Mend\le3\,\OPT$.
\end{proof}

\section{The lower bound}\label{sec:lb}

In this section we prove \Cref{thm:lb}: the trade-off between serving late and serving early, which the choice of $b$ balances in \Cref{sec:alg}, is unavoidable, even for randomized algorithms.
By Yao's principle~\cite{Yao77}, it suffices to give a random instance on which every deterministic non-clairvoyant algorithm pays, in expectation, $\Omega(\log n/\log\log n)$ times as much as \OPT.
In our instance, the server is dragged across the line, so requests that arrive behind it get farther from it over time.
Only \OPT knows in advance when a request will become due.
A non-clairvoyant algorithm must decide whether to go back for a request before it is due, which is wasted if the algorithm later visits its point for different reasons, or to wait, which becomes expensive as the server gets farther from the request.
We pose this dilemma at~$\Theta(\log n/\log\log n)$ distance scales at once, so that an algorithm pays about $n$ at each scale, while \OPT pays $\O(n)$ in total.

\subsection{Construction}\label{sec:construction}

\begin{figure}[tbp]
  \centering
  \pgfmathsetseed{7}
  \begin{tikzpicture}[x=0.1cm,y=0.06cm]
    \draw[->] (0,0) -- (131,0) node[above left] {step};
    \draw[->] (0,0) -- (0,136) node[above] {point};
    \node[left] at (0,129) {$n$};
    \draw[forced] (1,1) -- (129,129);
    \foreach \a in {2,...,126}{
        \pgfmathtruncatemacro{\p}{\a-1}
        \draw[class1] (\a,\p) node[class1arrival] {} -- (\a+3,\p);
        \pgfmathrandominteger{\rand}{1}{3}
        \ifnum\rand=1 \node[deadline,inner sep=.35pt] at (\a+3,\p) {};\fi
      }
    \foreach \a in {5,9,...,117}{
        \pgfmathtruncatemacro{\p}{\a-4}
        \draw[class2] (\a,\p) node[class2arrival] {} -- (\a+12,\p);
        \pgfmathrandominteger{\rand}{1}{3}
        \ifnum\rand=1 \node[deadline] at (\a+12,\p) {};\fi
      }
    \foreach \a in {17,33,49,65,81}{
        \pgfmathtruncatemacro{\p}{\a-16}
        \draw[class3] (\a,\p) node[class3arrival] {} -- (\a+48,\p);
        \pgfmathrandominteger{\rand}{1}{3}
        \ifnum\rand=1 \node[deadline,inner sep=1pt] at (\a+48,\p) {};\fi
      }
    \draw (129,1) -- (129,-1) node[below] {$n$};
    \begin{scope}[shift={(4,105)}]
      \draw[forced] (0,24) -- (6,24); \node[right] at (7,24) {forced path: point $t$ in step $t$};
      \draw[class1] (0,18) node[class1arrival] {} -- (6,18); \node[right] at (7,18) {class 1: arrives at gap $g_1=1$};
      \draw[class2] (0,12) node[class2arrival] {} -- (6,12); \node[right] at (7,12) {class 2: arrives at gap $g_2=4$};
      \draw[class3] (0,6) node[class3arrival] {} -- (6,6); \node[right] at (7,6) {class 3: arrives at gap $g_3=16$};
      \node[deadline,inner sep=1pt] at (3,0) {}; \node[right] at (7,0) {deadline of urgent request};
    \end{scope}
  \end{tikzpicture}
  \caption{
    Adversarial input with three classes ($c=3$) and $n=129$, so $g_1=1$, $g_2=4$, and~$g_3=16$.
    Each class-$j$ request is drawn from its arrival (dot) to the step in which its gap is~$g_{j+1}$.
    Its gap is the vertical distance to the black line.
    Each request has its deadline at gap~$g_{j+1}$ with probability~$1/c=1/3$ (red triangle) and at the end of the forced path otherwise.
  }
  \label{fig:construction}

\end{figure}
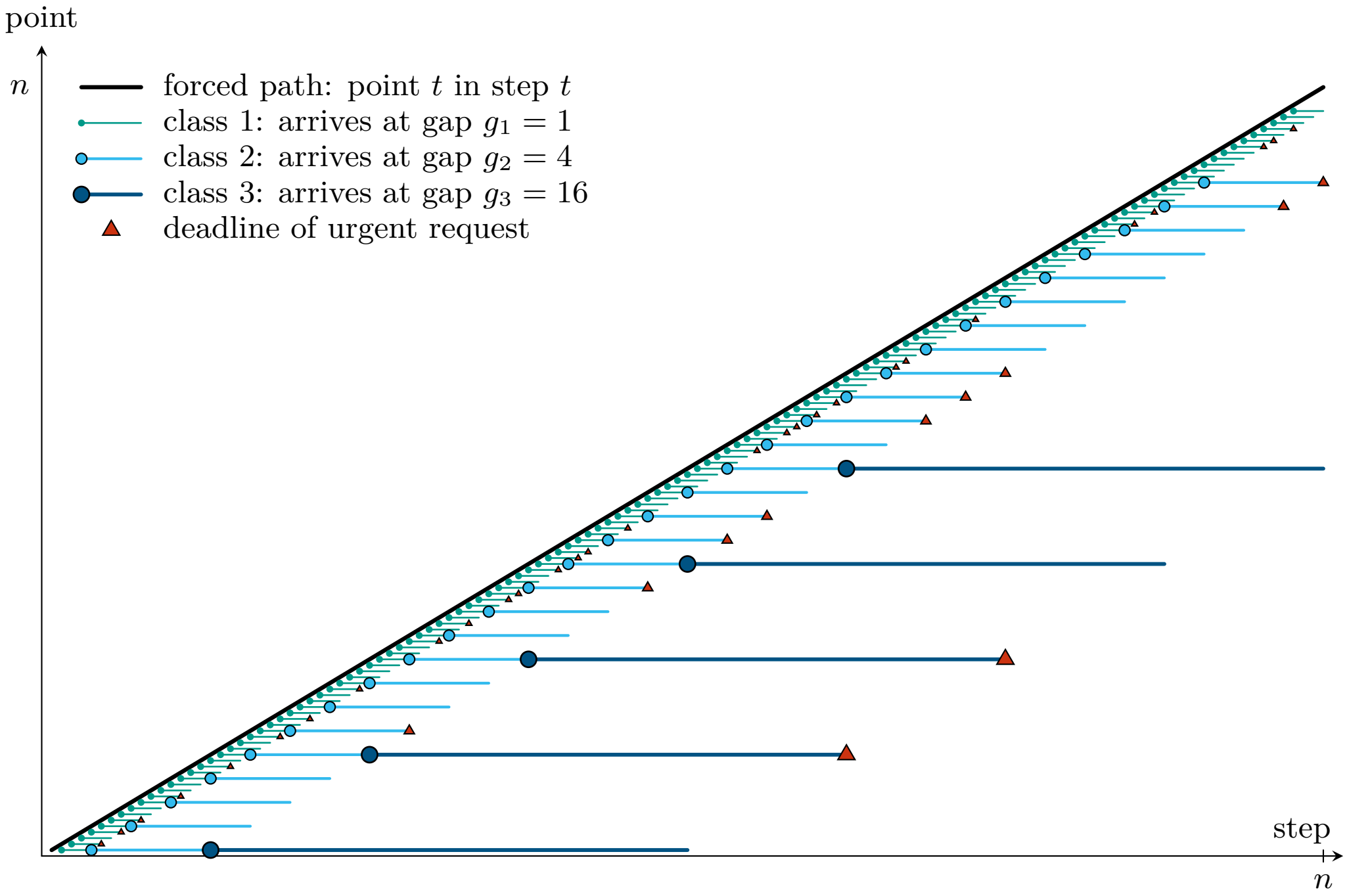

We assume $n\ge16$, and we let $c$ be the largest integer with $(c+1)^c\le(n-1)/2$.
This is well defined as $c=1$ satisfies this inequality, and gives $c = \Omega(\log n/\log\log n)$\footnote{It can be checked that $c\coloneq \lfloor\log(n)/(2\log\log(n))\rfloor$ satisfies $(c+1)^c\le (n-1)/2$.}.
The construction is illustrated in \Cref{fig:construction} for $n=129$.
All requests arrive at integer times and have integer deadlines.
We call the time interval $[t,t+1)$ \emph{step}~$t$.
The server starts at point $1$.

\subparagraph*{Forced path.}
In each step $t\in\{1,\dots,n\}$, a request arrives at point $t$ with deadline $t$.
So every algorithm, \OPT included, visits $t$ in step $t$.
We call this the \emph{forced path}.

\subparagraph*{Urgent requests.}
Additionally, we release so-called \emph{class requests} to the left of the forced path.
We define the \emph{gap} of a request $r$ in step $t$ as $\gap_r(t)\coloneq t-p_r$, i.e., how far it lies behind the forced path.
The gap is positive at the request's arrival and grows by $1$ per step.
We make a class request that arrives at gap $g$ \emph{urgent} with probability $\smash{\frac1c}$, independently for all requests, and then its deadline is $cg$ steps after its arrival, when its gap is $(c+1)g$.
Otherwise, its deadline is $n+1$, after the forced path, so that an algorithm could serve all class requests that are not urgent together at the end, at almost no additional cost.
A non-clairvoyant algorithm learns whether the request is urgent only once its gap is $(c+1)g$, by whether its deadline expires or not, so it faces a dilemma.
If it serves the request earlier, it has to go back from the forced path to the request, which costs at least $g$ and is wasted if the request is not urgent.
If it waits, it has to go back $(c+1)g$ if the request is urgent, which costs more than $g$ in expectation.
Either way, it pays about $g$, whereas \OPT, which knows the urgent requests, serves each of them on arrival by a detour of length $2g$, which costs $2g/c$ in expectation.

\subparagraph*{Classes.}
The dilemma gives a ratio of about $c$ for a single request, but the costs of different requests need not add up, since an algorithm that goes back serves all pending requests on its way.
If all class requests arrived at the same gap $g$, an algorithm could go back $(c+1)g$ every $cg$ steps, serving every class request before its gap exceeds $(c+1)g$, and pay only $\O(n)$.
Therefore, we let the classes arrive at gaps that grow geometrically, which places them in different ranges of gaps.
Class $j\in\{1,\dots,c\}$ has the \emph{arrival gap}
\[
  g_j\coloneq(c+1)^{j-1},
\]
so $g_1=1$ and $(c+1)g_j=g_{j+1}$.
A class-$j$ request arrives at gap $g_j$ and, if it is urgent, becomes due at gap $g_{j+1}$.
For each step $a\in\{g_j+1,2g_j+1,3g_j+1,\dots\}$ with $a+cg_j\le n$, a class-$j$ request arrives in step $a$ at gap $g_j$, i.e., at point $a-g_j$.
So in each step, the class-$j$ requests with gap at most $g_{j+1}$ have gaps $g_j$ apart, and class $j$ has about $n/g_j$ requests overall, with total arrival gap about $n$.
Then, by going back $x$ units, an algorithm serves class requests of total arrival gap only $\O(x)$ before it knows whether they are urgent, across all classes (\Cref{sec:lb-alg}), so serving early costs it about $n$ per class.

\subsection{Proof of \texorpdfstring{\Cref{thm:lb}}{Theorem \ref{thm:lb}}}

In \Cref{sec:lb-opt}, we show that \OPT's cost is asymptotically no larger than the cost of the forced path.
\begin{restatable}{proposition}{propLBOpt}\label{lem:lb-opt}
  $\E[\OPT]=\O(n)$.
\end{restatable}

On the other hand, every online algorithm pays at least about $c$ times the forced path's cost, which we show in \Cref{sec:lb-alg}.

\begin{restatable}{proposition}{propLBAlg}\label{lem:lb-alg}
  $\E[\ALG]=\Omega(cn)$.
\end{restatable}

Together, the competitive ratio is at least $c=\Omega(\log n/\log \log n)$.
\lbtheorem*

\begin{proof}[Proof of \Cref{thm:lb}]
  By Yao's principle~\cite{Yao77}, the competitive ratio of any randomized non-clairvoyant algorithm is bounded below by $\smash{\min_\ALG \frac{\E[\ALG(\sigma)]}{\E[\OPT(\sigma)]}}$ if $\sigma$ is drawn from a distribution over instances and the minimum is over deterministic non-clairvoyant algorithms \ALG.
  By \Cref{lem:lb-opt,lem:lb-alg}, this is at least
  \[
    \frac{\E[\ALG]}{\E[\OPT]}=\Omega(c) = \Omega(\log n/\log\log n)
  \]
  on the instance of \Cref{sec:construction}.
\end{proof}

\subsection{\OPT's cost}\label{sec:lb-opt}

\OPT knows the urgent requests, so it serves each urgent class-$j$ request on arrival, when it is closest to the forced path, and leaves all other class requests to the end.
This costs $\O(n)$.

\propLBOpt*
\begin{proof}
  \OPT costs at most as much as the following solution.
  \begin{itemize}
    \item It follows the forced path: in each step $t\in\{2,\dots,n\}$, it moves from $t-1$ to $t$.
          This costs~$n-1$ in total and serves all requests of the forced path at their deadlines.
    \item In each step $a$ in which urgent requests arrive, it makes a detour: before moving from~$a-1$ to $a$, it moves out to an urgent request, and then back to $a-1$.
          This costs $2g_j$ for each urgent class-$j$ request.
    \item In step $n+1$, it moves from $n$ to $1$, at cost $n-1$, which serves all other class requests.
  \end{itemize}
  So \OPT pays at most $2(n-1)$ for the forced path and the move in step $n+1$, plus $2g_j$ for each urgent class-$j$ request.
  Class $j$ has at most $(n-1)/g_j$ requests, as they arrive in steps~$a\le n$ for which $a-1$ is a multiple of $g_j$, and each of them is urgent with probability $\smash{\frac1c}$.
  Therefore
  \[
    \E[\OPT]\ \le\ 2(n-1)+\sum_{j=1}^{c}\frac{n-1}{g_j}\cdot\frac1c\cdot2g_j\ =\ 4(n-1).\qedhere
  \]
\end{proof}

\subsection{\ALG's cost}\label{sec:lb-alg}

Fix a deterministic non-clairvoyant algorithm \ALG.
We show that $\E[\ALG]=\Omega(cn)$ by comparing the cost of \ALG with the total arrival gap of the class requests, which is about $n$ per class.
As in the dilemma, \ALG serves each class request either early, by going back to it, or late, and then it has to go back $c+1$ times as far if the request is urgent.
So we first measure how far \ALG goes back behind the forced path in each step, and what this costs:
We define the \emph{reach} in step $t$ as $\reach_t\coloneq t-\min\{p: \ALG \text{ visits }p\text{ during step }t\}$, i.e., how far \ALG moves back behind the forced path at position $t$.

\begin{lemma}[reach]\label{lem:reach}
  If a class request $r$ is served in step $t$, then $\gap_r(t)\le \reach_t$.
  Moreover,~$\ALG\ge\sum_{t=1}^{n}\reach_t$.
\end{lemma}
\begin{proof}
  In step $t$, the smallest position that $\ALG$ visits is $t-\reach_t$ by definition of $\reach_t$.
  If~$r$ is served in step $t$, its position $p_r$ is visited, hence $t-\reach_t\le p_r$.
  With $\gap_r(t)=t-p_r$, this proves the first claim.
  The server visits $t-\reach_t$ and $t$ during step $t$, so it moves at least $\reach_t$.
  Summing over $t$ gives the second claim.
\end{proof}

We call a class-$j$ request $r$ \emph{late} if \ALG has not served it right before the step $t$ in which $\gap_r(t)=g_{j+1}$, and \emph{early} otherwise.
Let $L$ be the set of late class requests, $\overline L$ the set of early ones and~$U$ the set of urgent ones, and for a set $X$ of class requests, let~$g(X)\coloneq\sum_{r\in X}g_{j_r}$ be their total arrival gap, where $j_r$ is the class of $r$.

We calculate a lower bound on \ALG's cost by comparing the reach of \ALG in all steps with the total arrival gaps of the class requests, which we can calculate from our construction.
By \Cref{lem:reach}, the step in which \ALG serves an early class-$j$ request has reach at least $g_j$ (its arrival gap).
However, these costs do not simply add up, since \ALG serves multiple class requests together.
Instead, we can use the geometric increase in the arrival gaps to ensure that \ALG still pays at least half the total arrival gap of the served requests.
We prove this first for requests served early.

\begin{restatable}[early service]{lemma}{earlylemma}\label{lem:early}
  $\sum_{t=1}^{n}\reach_t\ge\frac12\,g(\overline L)$.
\end{restatable}
\begin{proof}
  Fix some class $j$ and a step $t$, and write $\overline L_{t,j}$ for the early class-$j$ requests served in step~$t$.
  Class-$j$ requests have gaps $g_j$ apart, so $|\overline L_{t,j}|\le \lfloor \smash[b]{\max_{r\in \overline L_{t,j}}}\gap_r(t)/g_j \rfloor$.
  By \Cref{lem:reach}, \ALG serves only class-$j$ requests $r$ with $\gap_r(t)\le \reach_t$ in step $t$, i.e., $\smash[b]{\max_{r\in \overline L_{t,j}}}\gap_r(t)\le \reach_t$.
  Moreover, by definition of early requests, $\smash[b]{\max_{r\in \overline L_{t,j}}}\gap_r(t)< g_{j+1}=(c+1)g_j$.

  Lastly, observe that by \Cref{lem:reach}, all requests in $\overline L_{t,j}$ must have $g_j\le \reach_t$.
  Let~$j_{\max}\coloneq \max\{j: g_j\le \reach_t\}$ be the largest class that satisfies this, or $0$ if there is none.
  Then, we have
  \begin{align*}
    \sum_j g(\overline L_{t,j}) & =\sum_{j=1}^{j_{\max}}g_j\cdot |\overline L_{t,j}|
    \le\sum_{j=1}^{j_{\max}}g_j\cdot \left \lfloor\frac{\max_{r\in \overline L_{t,j}}\gap_r(t)}{g_j}\right \rfloor \\
                                & \le \sum_{j=1}^{j_{\max}}\min\{\reach_t,cg_j\}
    \le \reach_t+c\sum_{j=1}^{j_{\max}-1}g_j                                                                       \\
                                & \le \reach_t+g_{j_{\max}}\le 2\reach_t.\tag{by a geometric sum}
  \end{align*}
  Summing over all steps gives the claim.
\end{proof}

For the late requests, only urgent ones force \ALG to pay.
As \ALG cannot tell the urgent requests from the others before they become due, a $\smash{\frac1c}$ share of the late requests' arrival gap belongs to urgent requests, in expectation.
This is the only place where we use that \ALG is non-clairvoyant.

\deferredproof
\begin{restatable}[late service]{lemma}{latelemma}\label{lem:late}
  $\E\bigl[\sum_{t=1}^{n}\reach_t\bigr]\ge\E[g(L)]$.
\end{restatable}
\begin{proof}[Proof idea]
  We show $\sum_{t=1}^{n}\reach_t\ge c\cdot g(L\cap U)$ and $\E[g(L\cap U)]=\smash{\frac1c}\,\E[g(L)]$.
  For the first part, by \Cref{lem:reach}, a step in which a late urgent class-$j$ request becomes due has reach at least~$g_{j+1}=(c+1)g_j$.
  As for early requests, we use the geometric increase of the classes' arrival gaps to account for all classes from which a request becomes urgent.

  For the second part, we observe that being late and being urgent are independent, and each request is urgent with probability $1/c$.
\end{proof}

Together, the two lemmas show that \ALG pays at least a quarter of the total arrival gap of all class requests, in expectation, which is about $n$ per class.

\propLBAlg*
\begin{proof}
  Class $j$ has a request arriving in each step $a\in\{g_j+1,2g_j+1,\dots\}$ with $a\le n-cg_j$, so it has $$
    \left\lfloor\frac {n-1-cg_j}{g_j}\right\rfloor>\frac {n-1-cg_j}{g_j}-1\overset{\text{def. of }g_{j}}{=}\frac{n-1-g_{j+1}}{g_j}
  $$
  requests.
  Since $g_{j+1}\le (c+1)^c\le \smash{\frac{n-1}2}$, this is at least $\smash{\frac{n-1}{2g_j}}$.
  Therefore, the requests of each class have total arrival gap at least $(n-1)/2$, and $g(\overline L)+g(L)\ge c(n-1)/2$.
  Hence
  \begin{align*}
    \E[\ALG] & \ge \E\Bigl[\sum_{t=1}^{n}\reach_t\Bigr]                  &  & \text{(by \Cref{lem:reach})}          \\
             & \ge \tfrac12\max\bigl\{\E[g(\overline L)],\E[g(L)]\bigr\} &  & \text{(by \Cref{lem:early,lem:late})} \\
             & \ge \tfrac14\,\E\bigl[g(\overline L)+g(L)\bigr]                                                      \\
             & \ge \frac{c(n-1)}8.                                       &  & \qedhere
  \end{align*}
\end{proof}

\section*{Disclosure of AI usage}
We used Claude Opus 5.5 to refine our original algorithm by adding reluctance, and to strengthen our existing $\Omega(\sqrt {\log n})$ lower bound by making the construction denser.
The Lean formalization was developed with Claude's assistance and independently verified.
This paper was entirely written by the authors and we take full responsibility for its content and correctness.

\bibliography{paper}

\appendix

\section{Deferred proofs for the upper bound}\label{app:hk}

\subsection{The delay invariant}\label{app:inv}

\delayinvariant*
\begin{proof}
  Since delay is continuous, requests arrive with delay $0$, and a full side triggers a service, it suffices to show that the walks of a service $\lambda$ maintain the invariant.
  The excursion and the sweeps only remove requests and do not change the distances of the remaining requests, so they maintain the invariant, and we examine only the home move.

  On side $\sigma_\lambda$, all requests remaining after the excursion are at distance more than $2d_\lambda$ from the old home.
  As $|v-h|<1$ before the virtual home move, the home moves by~$\ell_\lambda<1+d_\lambda/\gamma\le 1+d_\lambda$ in direction $\sigma_\lambda$, so $\ell_\lambda \le d_\lambda$ as both are integers.
  Hence, the new distance of each remaining request is more than $2d_\lambda-\ell_\lambda\ge\ell_\lambda$.
  The remaining requests lie beyond the critical request, so $\sigma_\lambda$ was not half-full at their distances before the home move: $\Delay_{\sigma_\lambda}(\dist_r)<\dist_r/2$ for each of them, where $\dist_r$ denotes its distance from the old home.
  Now to show that $\sigma_\lambda$ is not full at any distance, fix some $x>0$, and let $r$ be the farthest remaining request on side~$\sigma_\lambda$ within $x$ of the new home.
  If there is none, the delay there is $0$.
  Otherwise, $x>\ell_\lambda$ as above, and $\dist_r\le x+\ell_\lambda$, so the remaining requests within~$x$ of the new home have delay at most~$\Delay_{\sigma_\lambda}(\dist_r)<(x+\ell_\lambda)/2<x$.

  On side $-\sigma_\lambda$, the home moves away from the remaining requests.
  Thus, their distances increase, their delays do not change, and the invariant is maintained.
\end{proof}

\subsection{Towards services}\label{app:towards}

\towardslemma*
\begin{proof}
  The distance $|o-v|$ is $0$ at the start, as both servers start at the same point and~$v=h$ there, and it is never negative.
  By definition, the virtual home move of a towards service~$\lambda$ decreases $|o-v|$ by $d_\lambda/\gamma$.
  The distance increases only by moves of \OPT, by at most \OPT in total, and by the virtual home moves of away services $\lambda$, by at most $d_\lambda/\gamma$ each.
  As~$|o-v|$ is never negative, its total decrease $\Mtow$ is at most its total increase, which is at most~$\OPT+\Maway$.
\end{proof}

  \subsection{Charging the visited away services}\label{app:charged}

  In this section, we prove \Cref{lem:charged}.
  Throughout, assume $\gamma\ge48b$.
  We make the part of a decrease from $2^i$ down to $2^{i-1}$ that a service $\lambda\in\Laway\setminus(\Lunv\cup\Lexc)$ is charged to precise by so-called downcrossings.
  Here, we refine the steps further: we split every home move into moves of length~$1$, each of which starts a new step.
  Then in every step, at most one of $o$ and~$h$ changes, and by at most~$1$.

  \begin{definition}[downcrossing]\label{def:down}
    Let $i\ge0$ be an integer and $\sigma\in \{-1,1\}$ a side.
    An~\emph{$(i,\sigma)$-downcrossing} is an interval $D=[s,e]$ of steps with
    \begin{align*}
      &\sigma\cdot(o(s)-h(s))\ge2^i,\qquad \sigma\cdot(o(e)-h(e))\le2^{i-1},\\ 
      &\sigma\cdot(o(t)-h(t))\in(2^{i-1},2^i)\ \text{for all steps }t\in(s,e).
    \end{align*}
    We write $\mathcal D$ for the set of all downcrossings, for all $i$ and $\sigma$, and $i_D$ for the value $i$ of an~$(i,\sigma)$-downcrossing $D\in \mathcal D$.
  \end{definition}

  \begin{lemma}\label{lem:down}
    $\displaystyle\sum_{D\in\mathcal D}2^{i_D}\ \le\ 2\,(\OPT+\Mend)$.
  \end{lemma}
  \begin{proof}
    The value $o-h$ changes only when \OPT moves or when the home moves, so $o-h$ changes by at most $\OPT+\Mend$ in total.
    By definition of an $(i,\sigma)$-downcrossing $[s,e]$, $o-h$ changes at least $2^{i-1}$ between $s$ and $e$, and for all $t\in(s,e)$, $o(t)-h(t)$ lies in $(2^{i-1},2^i)$ if~$\sigma=+1$, and in~$(-2^i,-2^{i-1})$ if $\sigma=-1$, i.e., a downcrossing is a minimal such interval.
    So the downcrossings of one pair $(i,\sigma)$ are disjoint, and for different pairs $(i,\sigma)$, these intervals are disjoint, and hence their steps.
    Therefore, each change in $o-h$ is counted for at most one downcrossing, and $\sum_{D\in\mathcal D}2^{i_D-1}\le\OPT+\Mend$.
  \end{proof}

\begin{figure}[tbp]
    \centering
    \begin{tikzpicture}[x=0.95cm,y=0.42cm]
      \fill[pink!15] (0,7) rectangle (2.6,8) (2.6,2.5) rectangle (12.4,3.5);
      \fill[black!8] (0,8) rectangle (2.6,10) (2.6,3.5) rectangle (12.4,5.5);
      \node[right,pink,font=\footnotesize] at (12.4,2.5) {$h+2^{i-1}$};
      \node[right,font=\footnotesize] at (12.4,3.5) {$h+2^{i}$};
      \node[right,font=\footnotesize] at (12.4,5.5) {$h+2^{i+1}$};
      \node[black!60,font=\footnotesize] at (10.15,4.5) {level $i$};
      \draw[->] (0,0) -- (12.9,0) node[below left] {time};
      \draw[->] (0,0) -- (0,11) node[above right,xshift=-4pt] {position (right side up)};
      \draw[home] (0,6) -- (2.6,6) -- (2.6,1.5) -- (12.4,1.5);
      \node[orange,right,font=\footnotesize] at (12.4,1.5) {home $h$};
      \draw[reqseg] (0.6,9.5) -- (11.3,9.5); \node[req] at (0.6,9.5) {}; \node[above,blue] at (0.6,9.5) {$r_{\lambda_2}$};
      \draw[reqseg] (4.3,4.5) -- (8.8,4.5); \node[req] at (4.3,4.5) {}; \node[above,blue] at (4.3,4.5) {$r_{\lambda_1}$};
      \draw[optpath] (0,7.2) -- (1.5,9.5) -- (3,8.8) -- (5.3,4.5) -- (5.9,3.5) -- (7.3,2.5) -- (7.8,2) -- (12.4,2);
      \node[green,right] at (3.1,8.9) {\OPT};
      \draw[pink,line width=3pt,opacity=.7] (5.9,3.5) -- (7.3,2.5);
      \draw[pink,thick] (5.9,-0.15) -- (5.9,0.15); \draw[pink,thick] (7.3,-0.15) -- (7.3,0.15);
      \draw[pink,line width=2pt] (5.9,0) -- (7.3,0);
      \node[below,pink] at (6.6,0) {$D$};
      \foreach \x/\y/\l in {1.5/9.5/{s^{\mathrm{vis}}_{\lambda_2}},5.3/4.5/{s^{\mathrm{vis}}_{\lambda_1}}}{\draw[dotted] (\x,0) -- (\x,\y); \node[below] at (\x,0) {$\l$}; \node[optdot] at (\x,\y) {};}
      \draw[exc] (8.8,1.5) -- (8.8,8.5);
      \draw[orange,thick] (8.65,5) -- (8.95,5);
      \node[orange,anchor=south east,font=\footnotesize] at (8.7,4.95) {$d_{\lambda_1}$};
      \node[orange,left,font=\footnotesize] at (8.8,8.4) {$2d_{\lambda_1}$};
      \draw[brace] (9.0,9.5) -- (9.0,4.5) node[midway,right=4pt] {$>d_{\lambda_1}$};
      \draw[orange,line width=1.2pt] (11.3,1.5) -- (11.3,10.3);
      \draw[orange,line width=1.6pt,line cap=round,dash pattern=on 0pt off 3.5pt] (11.3,10.75) -- (11.3,12);
      \foreach \x/\l in {8.8/{\lambda_1},11.3/{\lambda_2}}{\draw[orange,thick] (\x,-0.15) -- (\x,0.15); \node[below,orange] at (\x,0) {$\l$};}
    \end{tikzpicture}
    \caption{Two services $\lambda_1,\lambda_2$ charged to the same downcrossing $D$ (pink).
      \OPT (green, dashed) visits the witnesses $r_{\lambda_2}$ and $r_{\lambda_1}$ (blue, from arrival until served) while it is $2^i$ to $2^{i+1}$ above the home (grey), so both services have level $i$. 
      The home (orange) moves by services not drawn.
      The excursion of $\lambda_1$ reaches $2d_{\lambda_1}$ but not $r_{\lambda_2}$, while $r_{\lambda_1}$ is within $d_{\lambda_1}$, so $r_{\lambda_2}$ is more than $d_{\lambda_1}$ beyond $r_{\lambda_1}$.
      }\label{fig:descent}
  \end{figure}
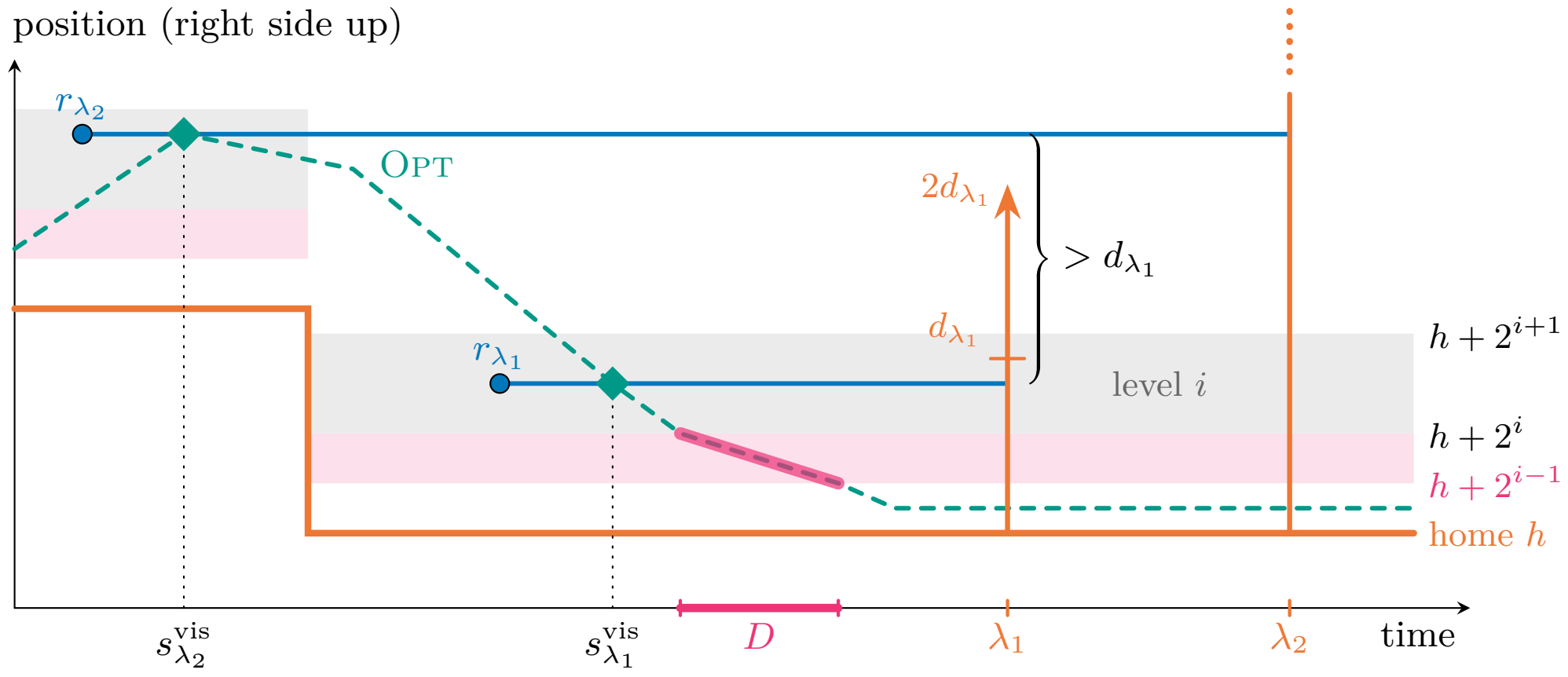

  Let $\lambda\in\Laway\setminus(\Lunv\cup\Lexc)$.
  As in \Cref{sec:visited}, we consider a service on the right side,~$\sigma_\lambda=+1$; for a service on the left side, replace $o-h$ by $h-o$.
  We let
  \[
    e\coloneq\min\{t>\svis_\lambda:o(t)-h(t)\le2^{i_\lambda-1}\},\qquad
    s\coloneq\max\{t<e:o(t)-h(t)\ge2^{i_\lambda}\}.
  \]
  By \Cref{lem:level}, $e$ exists and is no later than $\lambda$, and $s\ge\svis_\lambda$.
  So $D\coloneq[s,e]$ is an $(i_\lambda,+1)$-downcrossing with $\svis_\lambda\le s<e$.
  We charge $\lambda$ to $D$ (see also \Cref{fig:descent}), and write $\Lambda_D$ for the set of services charged to $D$.
  
  We next show that the cost of services charged to $D$ is at most $\O(b\cdot 2^{i_D})$.
  Combined with \Cref{lem:down}, this lets us bound the cost of all services in terms of $b\cdot(\OPT+\Mend)$.

  \begin{lemma}\label{lem:group}
    For every downcrossing $D\in\mathcal D$, $\displaystyle\sum_{\lambda\in\Lambda_D}d_\lambda<30b\cdot 2^{i_D}$.
  \end{lemma}
  \begin{proof}
    Let $D=[s,e]$ be an $(i,+1)$-downcrossing; the case of an $(i,-1)$-downcrossing is symmetric.
    Let $\lambda_1,\dots,\lambda_m$ be the services in $\Lambda_D$, in this order.
    For $q\in\{1,\dots,m\}$, let~$r_q\coloneq r_{\lambda_q}$ be the witness of $\lambda_q$.
    Each $r_q$ is pending at the start of $\svis_{\lambda_q}$, which comes before~$e$ and hence before $\lambda_1$, and it stays pending until the start of $\lambda_q$.
    Moreover, $r_q$ is to the right of the home throughout (\Cref{cor:side}).
    This lets us argue that, for~$q<m$,~$r_{q+1}$ must be beyond $r_q$ by at least $d_{\lambda_q}$, as the excursion of $\lambda_q$ does not serve it (see also \Cref{fig:descent}):
    it holds that $p_{r_{q+1}}-h(\lambda_q)>2d_{\lambda_q}$ since the excursion does not serve $r_{q+1}$, while~$p_{r_q}-h(\lambda_q)=\dist_{r_q}(\lambda_q)\le d_{\lambda_q}$ as $r_q$ is in the core of~$\lambda_q$.
    Hence $p_{r_{q+1}}-p_{r_q}>d_{\lambda_q}$.

    Summing this over all $q<m$, we get that $r_m$ must be beyond $r_1$, and therefore beyond~$h(\lambda_1)$, by at least $\smash[b]{\sum_{q<m}}d_{\lambda_q}$: 
    \begin{align*}
      \sum_{q<m}d_{\lambda_q} 
      & \le \sum_{q<m} (p_{r_{q+1}}-p_{r_q})
      = p_{r_m}-p_{r_1}
      < p_{r_m}-h(\lambda_1) \\
      & = \dist_{r_m}(\lambda_1). && \text{(by \Cref{cor:side})}
    \end{align*}

    \Cref{lem:cover} gives $\dist_{r_m}(\lambda_1)<3b\cdot\dist_{r_m}(\svis_{\lambda_m})$, and $\dist_{r_m}(\svis_{\lambda_m})<2^{i+1}$ as the service $\lambda_m$ has level $i$, i.e., $\dist_{r_m}(\lambda_1)<6b\cdot 2^i$.
    For the last service $\lambda_m$, we use \Cref{cor:level} and get the total bound
    \begin{align*}
      \sum_{\lambda\in\Lambda_D}d_\lambda & = \sum_{q<m}d_{\lambda_q}+d_{\lambda_m} \\
      & < \dist_{r_m}(\lambda_1)+d_{\lambda_m} \\
      & < 6b\cdot 2^i+24b\cdot 2^i && \text{(by \Cref{cor:level})} \\
      & = 30b\cdot 2^i. && \qedhere
    \end{align*}
  \end{proof}

  \chargedlemma*
  \begin{proof}
    Each service in $\Laway\setminus(\Lunv\cup\Lexc)$ is charged to one downcrossing, so
    \begin{align*}
      \sum_{\lambda\in\Laway\setminus(\Lunv\cup\Lexc)}d_\lambda & = \sum_{D\in\mathcal D}\ \sum_{\lambda\in\Lambda_D}d_\lambda \\
      & \le 30b\sum_{D\in\mathcal D}2^{i_D} && \text{(by \Cref{lem:group})} \\
      & \le 60b\,(\OPT+\Mend). && \text{(by \Cref{lem:down})} \qedhere
    \end{align*}
  \end{proof}

\section{Deferred proofs for the lower bound}\label{app:lb}

\subsection{\ALG's cost for late service}\label{app:service}

\latelemma*
\begin{proof}
  We show first that $\sum_{t=1}^{n}\reach_t\ge c\cdot g(L\cap U)$ for every randomized outcome, and then prove~$\E[g(L\cap U)]=\smash{\frac1c}\,\E[g(L)]$.

  For the first part, fix some step $t$ in which an urgent request becomes due.
  If it is late, \ALG must serve it in this step.
  Note that at most one request per class becomes due in each step, and an urgent class-$j$ request is due exactly at gap $(c+1)g_j=g_{j+1}$.
  By \Cref{lem:reach}, step $t$ therefore has $\reach_t\ge g_{j+1}$ if an urgent class-$j$ request becomes due.

  Now let $j$ be the largest class with a late urgent request that is due in step $t$.
  The late urgent requests due in step $t$ belong to the classes $1,\dots,j$, at most one per class, so their total arrival gap is at most $g_1+\dots+g_j=(g_{j+1}-1)/c \le \reach_t/c$, by the geometric sum.
  Summing over all steps gives $\sum_{t={1}}^{{n}}\reach_t\ge c\cdot g(L\cap U)$.

  To prove $\E[g(L\cap U)]=\smash{\frac1c}\,\E[g(L)]$, fix any class-$j$ request.
  Whether it is late is decided by the moves of \ALG in the steps before the one in which its gap is $g_{j+1}$.
  As \ALG is deterministic and non-clairvoyant, these moves depend only on the arrivals, which are fixed, and on which requests have been due so far.
  Whether a request is urgent is chosen independently for every request with probability $1/c$, and therefore independently of whether the request is late.
  This gives $\E[g(L\cap U)]=\smash{\frac1c}\,\E[g(L)]$ by linearity of expectation.
\end{proof}

\end{document}